\documentclass[aps,11pt]{revtex4}
\usepackage{dcolumn}
\usepackage{graphicx}
\usepackage{amsmath}
\usepackage{amsfonts}
\usepackage{amssymb}
\usepackage{psfrag}
\usepackage{wrapfig}
\usepackage{subfigure}
\usepackage{makeidx}
\usepackage{bm}
\usepackage{epsf}
\usepackage{hyperref}
\usepackage{placeins}

\usepackage{cases}
\usepackage{booktabs}
\usepackage{makecell}
\usepackage{multirow}
\usepackage{enumitem}
\usepackage{array}
\hypersetup{hypertexnames=false}

\makeatletter
\newcommand{\eq}[1]{Eq.~(\ref{#1})}
\newcommand{\ud}{\,\mathrm{d}\,}

\newcommand{\Rmnum}[1]{\uppercase\expandafter{\romannumeral #1}}
\newcommand{\ii}{\mathrm{i}}
\makeatother

\graphicspath{{figures/}{../figures/}}

\begin{document}
\raggedbottom
\setcounter{topnumber}{3}
\setcounter{totalnumber}{4}
\renewcommand{\topfraction}{0.95}
\renewcommand{\bottomfraction}{0.75}
\renewcommand{\textfraction}{0.08}
\renewcommand{\floatpagefraction}{0.78}
\setlength{\subfigtopskip}{2pt}
\setlength{\subfigbottomskip}{2pt}
\newlength{\spectrumpanelwidth}
\setlength{\spectrumpanelwidth}{0.435\textwidth}

\title{Quasinormal modes of nonlinearly scalarized black holes in Einstein--scalar--Gauss--Bonnet gravity}

\author{Ming Zhang$^{1}$\footnote{mingzhang0807@126.com},
De-Cheng Zou$^{2}$\footnote{Corresponding author: dczou@jxnu.edu.cn},
Meng-Yun Lai$^{2}$\footnote{mengyunlai@jxnu.edu.cn},
Hyat Huang$^{2}$\footnote{hyat@mail.bnu.edu.cn},
and Yun Soo Myung$^{3}$\footnote{ysmyung@inje.ac.kr}}

\affiliation{$^{1}$Faculty of Science, Xihang University, Xi'an 710077, China \\
$^{2}$School of Physics, Jiangxi Normal University, Nanchang 330022, China\\
$^{3}$Center for Quantum Spacetime, Sogang University, Seoul 04107, Republic of Korea}

\date{\today}

\begin{abstract}

\indent

We compute the  polar and axial  quasinormal modes of nonlinearly scalarized black holes in Einstein--scalar--Gauss--Bonnet gravity with a quartic--octic coupling $\beta$ by using direct integration and Chebyshev pseudospectral collocation.
We consider three branches of nonlinearly scalarized black holes labeled lower, primary, and third. It is important to analyze their stability for astrophysical applications according to the $\ell=0,1,2$ modes.  
For the monopole mode, we find purely growing modes on the lower branch and on the part of the third branch where the monopole equation is hyperbolic. The computed monopoles on the primary branch are damped.
All three branches have damped polar dipole, polar quadrupole, and axial quadrupole modes. Consequently, the primary branch could be a candidate for astrophysical applications because its computed $\ell=0,1,2$ modes are damped.

\end{abstract}


\maketitle

\section{Introduction}
\label{sec:intro}

In Einstein--scalar--Gauss--Bonnet (EsGB) gravity, a scalar coupling function $\zeta(\phi)$ coupled to the  Gauss--Bonnet invariant is an important trigger to obtain  black holes with scalar hair~\cite{Kanti:1995vq,Antoniou:2017acq,Antoniou:2017hxj}.
When $\zeta(\phi)$ begins with  quadratic order, Schwarzschild black hole  can develop a tachyonic scalar instability~\cite{Myung:2018iyq}, where infinite branches of scalarized black holes bifurcates from the threshold curve~\cite{Doneva:2017bvd,Silva:2017uqg}. This mechanism of  spontaneous scalarization  appeared earlier in neutron stars~\cite{Damour:1993hw}.
Moreover, higher-order terms in the coupling function have effects on  the nonlinear development and radial stability of the scalarized branches~\cite{Silva:2018qhn}, and  known scalarization is summarized  in Ref.~\cite{Doneva:2022ewd}.

However, for a scalar coupling  starting  at quartic order with both its zero first scalar derivative $\zeta_\phi(0)=0$ and second derivative $\zeta_{\phi\phi}(0)=0$, Schwarzschild black hole remains linearly stable against  scalar perturbation. In this case, a scalar perturbation with finite amplitude  can  drive nonlinear scalarization~\cite{Doneva:2021tvn}.
In an interesting  quartic--octic model, the octic nonlinear coefficient $\beta$ plays a crucial role in determining which of the lower, primary, and third branches survives and which branches meet at the maximum mass~\cite{EsGBPolynomial2024}. Consequently, scalarzied black holes on different branches can have the same ADM mass $M$ but different horizon scalars and scalar charges. Their thermodynamics and phase structure have been investigated in Refs.~\cite{Zou:2026thermo,Herdeiro:2026sur,Zhang:2026pyh}.

Quasinormal modes (QNMs) imply  the damped oscillations of test fields propagating around black hole, being subject to purely ingoing modes at the event horizon and purely outgoing modes at spatial infinity~\cite{Kokkotas:1999bd,Nollert:1999ji,Berti:2009kk,Konoplya:2011qq}.
In Einstein gravity, odd-parity (axial) and even-parity (polar) gravitational perturbations of a Schwarzschild black hole satisfy the Regge--Wheeler and Zerilli equations~\cite{Regge:1957td,Zerilli:1970se}, which possess distinct potentials,  yielding  identical QNM spectra.
here, the radiative boundary conditions define a non-Hermitian spectral problem~\cite{Nollert:1998ys}. Once any scalar hair solution is present, it modifies the axial potential and couples the polar perturbations to the scalar, thereby lifting the axial--polar degeneracy. 
It is well-known that  QNM  frequencies can be obtained by four methods: direct integration (DI)~\cite{Chandrasekhar:1975zza}, continued fractions~\cite{Leaver:1985ax,Nollert:1993zz}, WKB approximations~\cite{Schutz:1985km,Iyer:1986np}, and Chebyshev pseudospectral (PS) discretization~\cite{Jansen:2017oag,Lin:2016sch}. Here, we will adopt DI and PS methods to compute QNM frequencies. 

Studies of spontaneously scalarized EsGB black holes have revealed  radial instability~\cite{Blazquez-Salcedo:2018jnn}, loss of axial hyperbolicity~\cite{Blazquez-Salcedo:2020rhf}, and a splitting between gravitational-led and scalar-led polar modes~\cite{Blazquez-Salcedo:2020caw}. Furthermore, the angular and radial characteristic speeds can change their sign at different points along a particular scalarized branch~\cite{Minamitsuji:2024twp,Blazquez-Salcedo:2026gbt}.
We  wish to focus on examining the stability of three branches of nonlinearly scalarzied black holes by computing QNM frequency of  both axial and polar perturbations.   This study will indicate the relevance to astrophysical applications for each branch. 
Earlier perturbation studies on  nonlinearly scalarized black holes have  confined to showing radial stability of  the $\ell=0$ sector~\cite{Blazquez-Salcedo:2022omw,Zou:2026phantomRadial}. Therefore,  we will calculate the characteristic speeds,  and extend the modal analysis to polar $\ell=1,2$ and axial $\ell=2,3$ by choosing  three nonlinear couplings of  $\beta=0$, $100/8$, and $1000/8$.  We use a coupling of $M/\lambda$ to compare frequencies of coexisting solutions and follow the polar modes near the folds.

Our work is organized as follows. In Sec.~\ref{sec:pert}, we construct the background solutions, derive the perturbation equations, and examine their hyperbolicity. Then, Section~\ref{sec:results} presents the boundary conditions, numerical methods, and quasinormal spectra. Finally, we describe  our important  results in Sec.~\ref{sec:conclusion}, while Appendix~\ref{sec:methods} describes a detail for the frequency-domain methods.

\section{Linearized analysis of scalarized black holes}
\label{sec:pert}

\subsection{Three branch  solutions}
\label{sec:background}

Throughout this paper, we adopt geometrized units where $G=c=1$ and a metric signature of $(-,+,+,+)$.
We consider EsGB gravity with the action
\begin{equation}
S=\frac{1}{16\pi}\int \ud^4x\sqrt{-g}
\left[R-2\nabla_a\phi\nabla^a\phi+\lambda^2\zeta(\phi){\cal G}\right],\label{action}
\end{equation}
where ${\cal G}=R_{abcd}R^{abcd}-4R_{ab}R^{ab}+R^2$ is the Gauss--Bonnet invariant, $\lambda$ denotes a coupling constant with the dimension of length, and $\phi$ is a dimensionless real scalar field.
Varying \eq{action} with respect to the metric and scalar field yields the covariant equations of motion
\begin{align}
E_{ab}&\equiv G_{ab}+4\lambda^2 P_{acbd}\nabla^c\nabla^d\zeta
-2\partial_a\phi\partial_b\phi+g_{ab}(\nabla\phi)^2=0,\nonumber\\
{\cal S}&\equiv\Box\phi+\frac{\lambda^2}{4}\zeta_\phi{\cal G}=0,\label{eom}
\end{align}
where $\zeta_\phi=\ud\zeta/\ud\phi$ and $P_{abcd}$ is the double dual of the Riemann tensor,
\begin{equation}
P_{abcd}=R_{abcd}+g_{ad}R_{bc}-g_{ac}R_{bd}
+g_{bc}R_{ad}-g_{bd}R_{ac}
+\frac{R}{2}(g_{ac}g_{bd}-g_{ad}g_{bc}).\label{ptensor}
\end{equation}

We adopt the quartic--octic coupling defined as ~\cite{EsGBPolynomial2024}
\begin{equation}
\zeta(\phi)=\frac{\phi^4}{4}-\beta\phi^8,\qquad
\beta\in\Big\{0,\frac{100}{8},\frac{1000}{8}\Big\}.\label{coupling}
\end{equation}
Since both $\zeta_\phi(0)$ and $\zeta_{\phi\phi}(0)$ vanish at $\phi=0$, Schwarzschild black hole with metric function $f(r)=1-2M/r$ remains a linearly stable vacuum solution when employing  a massless scalar perturbation.
In this case, we need to find nonlinearly scalarzied black holes by solving full equations in Eq.(\ref{eom}). 
For static and spherically symmetric black holes, we introduce  the metric and scalar ansatz as
\begin{equation}
\ud s^2\equiv \bar{g}_{\mu\nu} dx^\mu dx^\nu=-A(r)\ud t^2+\frac{\ud r^2}{B(r)}+r^2\ud\Omega_2^2,
\qquad \bar{\phi}=\phi(r),\label{metric}
\end{equation}
where overbar $``{-}''$ means  the background geometry.
Substituting \eq{metric} into \eq{eom} produces three independent radial equations
\begin{align}
0={}&1-B-rB'-Br^2\phi'^2+2(3B-1)B'\lambda^2\zeta'+4B(B-1)\lambda^2\zeta'',\nonumber\\
0={}&1-B+Br^2\phi'^2-\frac{BA'}{A}\left[r+2(1-3B)\lambda^2\zeta'\right],\nonumber\\
0={}&B\phi''+\left(\frac{B'}{2}+\frac{BA'}{2A}+\frac{2B}{r}\right)\phi'
+\frac{\lambda^2}{4}\zeta_\phi{\cal G}.\label{staticradial}
\end{align}
Here, primes denote radial derivatives  with $\zeta'=\zeta_\phi\phi'$ and $\zeta''=\zeta_{\phi\phi}\phi'^2+\zeta_\phi\phi''$  and the Gauss--Bonnet invariant on the static background is given by
\begin{equation*}
{\cal G}=\frac{2}{r^2}\left[(3B-1)\frac{A'B'}{A}
+B(B-1)\left(\frac{2A''}{A}-\frac{A'^2}{A^2}\right)\right].
\end{equation*}

We integrate \eq{staticradial} outward from a regular horizon at $r=r_H$. The horizon expansion with horizon scalar $\phi_H=\phi(r_H)$ requires
\begin{equation}
\Delta_H=1-\frac{24\lambda^4\zeta_\phi(\phi_H)^2}{r_H^4}\ge0.\label{horizon_data}
\end{equation}
Then, the shooting solution is fixed by asymptotic flatness with $\phi_\infty\to0$. At large $r$, one has asymptotic forms 
\begin{equation}
A(r),\,B(r)=1-\frac{2M}{r}+O(r^{-2}),
\qquad
\phi(r)=\frac{Q_s}{r}+O(r^{-2}),\label{asymptotic_data}
\end{equation}
where $M$ is the ADM mass and $Q_s$ is the secondary scalar charge. We may use  the dimensionless scalar charge ratio defined by $q=Q_s/M$. We set $\lambda=1$ to find  the numerical solutions.

\begin{figure}[!htbp]
\centering
\subfigure[\enspace $\beta=0$]{\label{fig:static_phi_0}\includegraphics[width=0.47\textwidth]{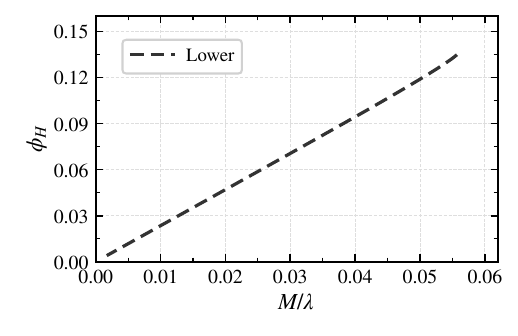}}
\hfill
\subfigure[\enspace $\beta=0$]{\label{fig:static_charge_0}\includegraphics[width=0.47\textwidth]{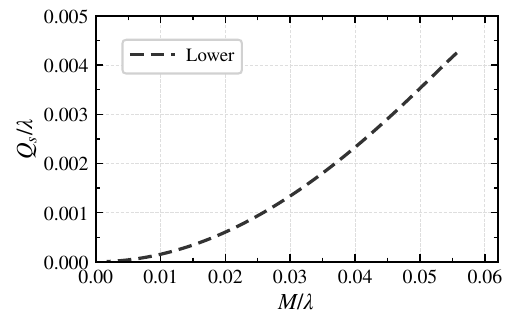}}
\par\smallskip
\subfigure[\enspace $\beta=100/8$]{\label{fig:static_phi}\includegraphics[width=0.47\textwidth]{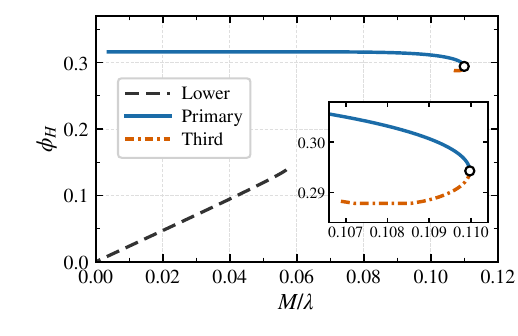}}
\hfill
\subfigure[\enspace $\beta=100/8$]{\label{fig:static_charge}\includegraphics[width=0.47\textwidth]{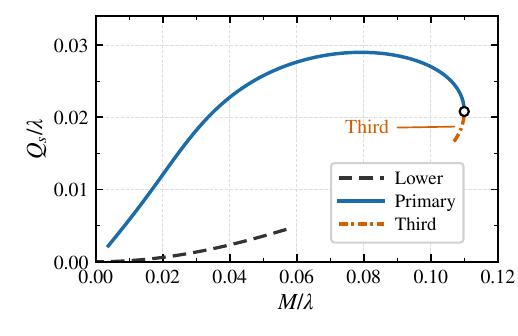}}
\par\smallskip
\subfigure[\enspace $\beta=1000/8$]{\label{fig:static_phi_1000}\includegraphics[width=0.47\textwidth]{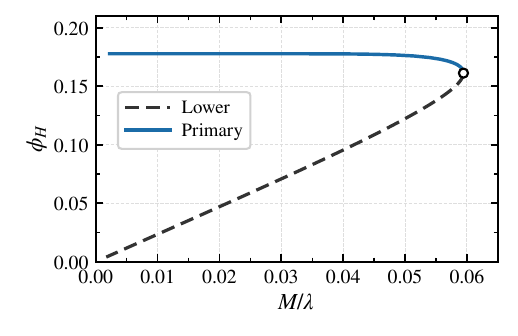}}
\hfill
\subfigure[\enspace $\beta=1000/8$]{\label{fig:static_charge_1000}\includegraphics[width=0.47\textwidth]{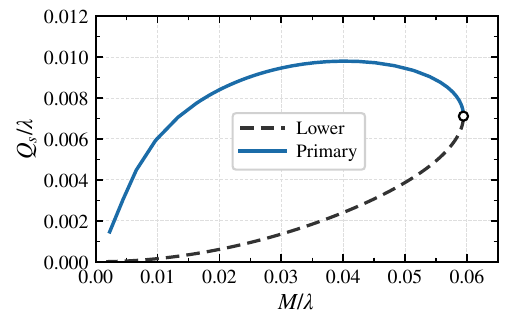}}
\caption{Horizon scalar $\phi_H$ (left column) and  scalar charge $Q_s/\lambda$ (right column) of nodeless scalarized black holes versus $M/\lambda$. The rows correspond to $\beta=0$, $100/8$, and $1000/8$ from top to bottom. The dark gray dashed, blue solid, and vermilion dash-dotted curves denote the lower, primary, and third branches, respectively. Open circles mark the primary--third fold at $M_{\max}/\lambda\simeq0.1100$ in the middle row and the lower--primary fold at $M_{\max}/\lambda\simeq0.0594$ in the bottom row. The inset in \protect\subref{fig:static_phi} shows the primary and third branches near their common fold.}\label{fig:static_branches}
\end{figure}

Figure~\ref{fig:static_branches} displays the appearance of three branches: primary, lower, and  third.  The last appears only  for $\beta=100/8$. It shows the horizon scalar  $\phi_H$ and the  scalar charge $Q_s/\lambda$ of the nodeless solutions as functions of $M/\lambda$ for three different $\beta$~\cite{EsGBPolynomial2024}.
At $\beta=0$ [Figs.~\ref{fig:static_phi_0} and \ref{fig:static_charge_0}], $\phi_H$ increases monotonically along the lower branch up to the horizon regularity boundary $\Delta_H=0$ at $M/\lambda\simeq0.0557$.
For $\beta=100/8$, the lower branch ends at $\Delta_H=0$ near $M/\lambda\simeq0.0569$. The primary and third branches meet at a separate fold at $M_{\max}/\lambda\simeq0.1100$, as shown in the inset of Fig.~\ref{fig:static_phi}.
Near the fold, the two solutions have nearly equal values of $\phi_H$. Over the mass interval where both branches coexist, $Q_s/\lambda$ increases on the primary branch and decreases on the third branch as $M/\lambda$ decreases [Fig.~\ref{fig:static_charge}].
For $\beta=1000/8$ [Figs.~\ref{fig:static_phi_1000} and \ref{fig:static_charge_1000}], the lower and primary branches meet at $M_{\max}/\lambda\simeq0.0594$.
Below $M_{\max}/\lambda\simeq0.0594$, the lower and primary scalarized solutions coexist with Schwarzschild black hole at the same ADM mass, with our mode analysis on the primary branch covering $0.0244\le M/\lambda\le0.0594$.

\FloatBarrier

\subsection{Perturbation scheme}

We introduce  the perturbed fields  around the background fields with $\eta$ a perturbation parameter as
\begin{equation}
g_{ab}=\bar g_{ab}+\eta h_{ab}+O(\eta^2),
\qquad
\phi=\bar\phi+\eta\vartheta+O(\eta^2).\label{linearexpansion}
\end{equation}
We keep linear term  in $\eta$ and take $h_{ab}$ and $\vartheta$ to have their time-dependence of  $e^{-\ii\omega t}$. A mode with $\mathrm{Im}(\omega)<0$ decays on the timescale $\tau/M$, whereas a purely imaginary root of $\omega=\ii\Gamma$ with $\Gamma>0$ grows exponentially on the timescale $t_g/M$, where $\tau$ and $t_g$ are defined by
\begin{equation}
\frac{\tau}{M}=\frac{1}{|\mathrm{Im}(M\omega)|},\qquad
\frac{t_g}{M}=\frac{1}{M\Gamma}.\label{timescales}
\end{equation}

We use the spherical-harmonic decomposition employed for dilatonic and scalarized charged black holes in Refs.~\cite{Pacilio:2018emd,Myung:2018jvi}. Spherical symmetry makes the spectrum independent of the azimuthal number, so we may set $m=0$. The polar and axial harmonics have parities $(-1)^\ell$ and $(-1)^{\ell+1}$  with respect to angular momentum  number $\ell$, respectively. For $\ell\ge2$, the EsGB polar sector contains one gravitational and one scalar degree of freedom, whereas the axial sector contains one gravitational degree of freedom. For $\ell=0$ or $1$, vanishing angular harmonics alter their constraint structure.
Hence, we describe polar and axial parts separately. 

\subsubsection{Polar perturbations}
\label{sec:pert_even}

For $\ell\ge 2$, the polar perturbations include both metric and scalar amplitudes. In the Regge--Wheeler gauge~\cite{Regge:1957td,Zerilli:1970se}, they take the form
\begin{equation}
h_{ab}=e^{-\ii\omega t}Y_{\ell 0}
\begin{pmatrix}
AH_0&H_1&0&0\\H_1&H_2/B&0&0\\0&0&r^2K&0\\0&0&0&r^2K\sin^2\theta
\end{pmatrix},\qquad
\vartheta=e^{-\ii\omega t}\chi Y_{\ell 0},\label{polarfields}
\end{equation}
where the five amplitudes $(H_0,H_1,H_2,K,\chi)$ depend on $r$ only.
The harmonic amplitude for the coupling perturbation is given by $\delta\zeta=\zeta_\phi\chi$. Two background coefficients appearing  in both the polar and axial equations are 
\begin{equation}
{\cal F}=1-2B'\lambda^2\zeta'-4B\lambda^2\zeta'',\qquad
{\cal G}_{\rm ax}=1-\frac{2BA'}{A}\lambda^2\zeta'.\label{axialcoef}
\end{equation}

Linearizing \eq{eom} and simplifying them with \eq{staticradial} yields the $tr$ and $rr$ metric equations 
\begin{align}
0={}&\left(1-\frac{4\lambda^2B}{r}\zeta'\right)
\left[\frac{LH_1}{2r^2}+\ii\omega\left(K'-\frac12\left(\frac{A'}{A}-\frac{2}{r}\right)K\right)\right]\nonumber\\
&-\frac{\ii\omega}{r^2}\left[r+2(1-3B)\lambda^2\zeta'\right]H_2
+\frac{2\ii\omega\lambda^2(B-1)}{r^2}\left[\frac{A'}{A}\delta\zeta-2(\delta\zeta)'\right]
+2\ii\omega\phi'\chi,\label{polartr}\\
0={}&\left[r+2(1-3B)\lambda^2\zeta'\right]\left(H_0'+\frac{2\ii\omega}{A}H_1\right)
+\left(\frac{1}{B}-\frac{6BA'}{A}\lambda^2\zeta'\right)H_2-\frac{L}{2B}\left(1-\frac{4\lambda^2B}{r}\zeta'\right)H_0\nonumber\\
&-r\left[1+\frac{A'}{2A}(r-12B\lambda^2\zeta')\right]K'
+\left[\frac{(L-2){\cal G}_{\rm ax}}{2B}-\frac{\omega^2r^2}{AB}\left(1-\frac{4\lambda^2B}{r}\zeta'\right)\right]K\nonumber\\
&+2(3B-1)\frac{A'}{A}\lambda^2(\delta\zeta)'
+\left[\frac{4(B-1)\omega^2}{AB}-\frac{2LA'}{Ar}\right]\lambda^2\delta\zeta
+2r^2\phi'\chi'\label{polarrr}
\end{align}
with $L=\ell(\ell+1)$. 
Projecting the mixed components $\delta E_{t\Omega}=0$ and $\delta E_{r\Omega}=0$ (with $\Omega\in\{\theta,\varphi\}$ on the unit two-sphere) onto the polar vector harmonic $D_\Omega Y_{\ell 0}$, where $D_\Omega$ denotes the covariant derivative on the sphere, leads to 
\begin{align}
0={}&B\left[\left(1-\frac{4\lambda^2B}{r}\zeta'\right)H_1\right]'
+\left(1-\frac{4\lambda^2B}{r}\zeta'\right)
\left[\frac{1}{2}\left(B'+\frac{BA'}{A}\right)H_1+\ii\omega H_2\right]\nonumber\\
&+\ii\omega{\cal F}K-\frac{4\ii\omega B'}{r}\lambda^2\delta\zeta,\label{polartA}\\
0={}&\frac{1}{2}\left(1-\frac{4\lambda^2B}{r}\zeta'\right)
\left[H_0'+\frac{1}{2}\left(\frac{A'}{A}-\frac{2}{r}\right)H_0+\frac{\ii\omega}{A}H_1\right]\nonumber\\
&+\frac{2+(r-12B\lambda^2\zeta')A'/A}{4r}H_2-\frac{{\cal G}_{\rm ax}}{2}K'
+\frac{2BA'}{Ar}\lambda^2(\delta\zeta)'
-\frac{2BA'}{Ar^2}\lambda^2\delta\zeta-2\phi'\chi.\label{polarrA}
\end{align}
For $\ell\ge2$, the trace-free angular equation gives one algebraic constraint as 
\begin{equation}
0={\cal F}H_0-{\cal G}_{\rm ax}H_2
+2\left(\frac{A'B'}{A}+\frac{2BA''}{A}-\frac{BA'^2}{A^2}\right)\lambda^2\delta\zeta.\label{polarconstraint}
\end{equation}
Moreover, the linearized scalar  equation takes a long form
\begin{align}
0={}&B\chi''+\left(\frac{B'}{2}+\frac{BA'}{2A}+\frac{2B}{r}\right)\chi'
+\left(\frac{\omega^2}{A}-\frac{L}{r^2}+\frac{\lambda^2}{4}\zeta_{\phi\phi}{\cal G}\right)\chi+\frac{B\phi'}{2}(-H_0'-H_2'+2K')
\nonumber\\
&-\left[B\phi''+\left(\frac{B'}{2}+\frac{BA'}{2A}+\frac{2B}{r}\right)\phi'\right]H_2
-\frac{\ii\omega B\phi'}{A}H_1+\frac{\lambda^2}{4}\zeta_\phi\delta{\cal G}_\ell,\label{compactscalar}
\end{align}
where the harmonic amplitude of perturbed Gauss--Bonnet invariant is given by 
\begin{align}
\delta{\cal G}_\ell={}&-\frac{4B(B-1)}{r^2}H_0''
-\frac{2}{r^2}\left[(3B-1)B'+2B(B-1)\frac{A'}{A}\right]H_0'
+\frac{2LB'}{r^3}H_0\nonumber\\
&-\frac{8\ii\omega B(B-1)}{Ar^2}H_1'
-\frac{4\ii\omega(3B-1)B'}{Ar^2}H_1
-\frac{2B(3B-1)A'}{Ar^2}H_2'\nonumber\\
&-\frac{2}{r^2}\left[(6B-1)\frac{A'B'}{A}
+2B(2B-1)\frac{A''}{A}-B(2B-1)\frac{A'^2}{A^2}
-\frac{2(B-1)\omega^2}{A}+\frac{LBA'}{Ar}\right]H_2\nonumber\\
&+\frac{4B^2A'}{Ar}K''
+\frac{2B}{r^2}\left[\frac{4BA'}{A}
+r\left(\frac{3A'B'}{A}+\frac{2BA''}{A}-\frac{BA'^2}{A^2}\right)\right]K'\nonumber\\
&+\left[\frac{2-L}{r^2}\left(\frac{A'B'}{A}+\frac{2BA''}{A}-\frac{BA'^2}{A^2}\right)
+\frac{4\omega^2 B'}{Ar}\right]K.\label{deltaGBexplicit}
\end{align}
Note that the trace-free angular \eq{polarconstraint} relates $H_0$ and $H_2$ algebraically. Using it together with the $tr$, $rr$, and angular-vector equations to eliminate the constrained amplitudes and their derivatives gives a  first-order system with  $\{H_1,K,\chi,\chi'\}$.
When $\phi=0$ (without scalar hair), this system  is  split  into the  Zerilli equation and the massless scalar equation with potential $f(r)(L/r^2+2M/r^3)$ for Schwarzschild black hole.

For the  monopole ($\ell=0$), the angular-vector and trace-free tensor harmonics vanish.  Here, considering $K=H_1=0$, Eqs.~(\ref{polartr}) and (\ref{polarrr}) at $\omega\ne0$ give two metric responses
\begin{eqnarray}
H_2 &&= \frac{2(B-1)\lambda^2\big[(A'/A)\delta\zeta-2(\delta\zeta)'\big]+2r^2\phi'\chi}{D},\nonumber\\
H_0' &&=-\frac{1}{D}\left[\left(\frac{1}{B}-\frac{6BA'}{A}\lambda^2\zeta'\right)H_2
   +2(3B-1)\frac{A'}{A}\lambda^2(\delta\zeta)' \right.\nonumber\\
   &&\left.+\frac{4(B-1)\omega^2\lambda^2}{AB}\delta\zeta+2r^2\phi'\chi'\right]\label{monopoleconstraints}
\end{eqnarray}
with $D=r+2(1-3B)\lambda^2\zeta'$ and $\delta\zeta=\zeta_\phi\chi$.  Substituting \eq{monopoleconstraints} into  \eq{compactscalar} with $L=K=H_1=0$ in \eq{compactscalar} and \eq{deltaGBexplicit}  defines the reduced scalar operator ${\cal L}_\omega$. After cancellation  of two terms proportional to $\omega^2\chi'$ in  $H_0''$ and $\omega^2H_2$, one finds the reduced scalar equation 
\begin{equation}
{\cal L}_\omega[\chi]=p_2\chi''+p_1\chi'+(q_0+\omega^2q_2)\chi=0.\label{radialtimecoefficients}
\end{equation}
Four coefficients at a radius $r_0$ are obtained from the same background $A(r),B(r),\phi(r)$ when evaluating the operator on a constant, a linear function, and a quadratic function as 
\begin{align}
q_0(r_0)&={\cal L}_0[1](r_0),
& q_2(r_0)&=\frac{{\cal L}_\omega[1](r_0)-{\cal L}_0[1](r_0)}{\omega^2},\nonumber\\
p_1(r_0)&={\cal L}_0[r-r_0](r_0),
& p_2(r_0)&={\cal L}_0[(r-r_0)^2/2](r_0).\label{monopole_coefficients}
\end{align}
Here,  ${\cal L}_0$ is the $\omega$-independent part of the reduced operator after eliminating the metric constraints  and any $\omega\ne0$ gives the same $q_2$.  The radial derivatives in these expressions act on the static numerical  solution to \eq{staticradial} and on the indicated polynomial.

Furthermore, for  $p_2/q_2>0$, we introduce a characteristic coordinate $\rho_0$ and rescale the field as 
\begin{equation}
\frac{\ud\rho_0}{\ud r}=\sqrt{\frac{q_2}{p_2}},\qquad
\Psi_0=N_0\chi,\qquad
N_0=\left(\frac{q_2}{p_2}\right)^{1/4}
     \exp\!\left(\frac12\int^r\frac{p_1}{p_2}\,\ud r\right),\label{radialtransform}
\end{equation}
which  gives the master equation
\begin{equation}
\frac{\ud^2\Psi_0}{\ud\rho_0^2}+[\omega^2-V_0(r)]\Psi_0=0.\label{radialtimemaster}
\end{equation}
with
\begin{equation}
V_0=-\frac{q_0}{q_2}+\frac{1}{N_0}\frac{\ud^2N_0}{\ud\rho_0^2}.\label{radialtimemaster-V}
\end{equation}
In the Schwarzschild limit of $\phi\to0$, one finds the known case with  $\Psi_0=r\chi$ and $V_0=2Mf(r)/r^3$.

For the polar dipole ($\ell=1$), the angular-vector harmonics survive while the trace-free tensor harmonics vanish. Here, one has $h_{tA}=h_{rA}=K=0$ and  the dipole equations are given by (\ref{polartr}), (\ref{polarrr}), (\ref{polartA}), (\ref{polarrA}), and (\ref{compactscalar}) with $L=2$.
Removing the residual dipole gauge modes, one has  the gauge-invariant combination
\begin{equation}
\Psi_1=\chi+\frac{r\phi'}{rB'/B-2+2/B}H_2,\label{dipoleinvariant}
\end{equation}
as a single  scalar degree of freedom coupled to its constrained metric response.
At $\phi=0$, $r\Psi_1$ reduces to the $\ell=1$-scalar with its potential $f(r)(2/r^2+2M/r^3)$ around Schwarzschild black hole.

\subsubsection{Axial perturbations}
\label{sec:pert_odd}

Because the scalar perturbation belongs to even parity, the axial sector involves  metric perturbations only. In the famous Regge--Wheeler gauge,  the axial metric perturbation for $\ell\ge 2$ takes the form
\begin{equation}
h_{ab}=e^{-\ii\omega t}X_\varphi
\begin{pmatrix}
0 & 0 & 0 & h_0\\
0 & 0 & 0 & h_1\\
0 & 0 & 0 & 0\\
h_0 & h_1 & 0 & 0
\end{pmatrix},
\qquad
X_A=-\epsilon_A{}^BD_BY_{\ell 0}.\label{axialansatz}
\end{equation}
The rows and columns are ordered as $(t,r,\theta,\varphi)$ with two amplitudes $h_0$ and $h_1$ and $X_\theta=0$ for $m=0$.
Two linearized metric equations reduce to two coupled first-order equations 
\begin{align}
0={}&\ii\omega\left(h_0'-\frac{2h_0}{r}\right)
+\left[\frac{A(L-2){\cal G}_{\rm ax}}{r(r-4\lambda^2B\zeta')}-\omega^2\right]h_1,\label{axialconstraints}\\
0={}&\frac{\ii\omega{\cal F}}{A}h_0
+B{\cal G}_{\rm ax}\left[h_1'+\left(\frac{A'}{2A}+\frac{B'}{2B}
+\frac{{\cal G}_{\rm ax}'}{{\cal G}_{\rm ax}}\right)h_1\right].\label{axialconstraint2}
\end{align}

Eliminating $h_0$ and introducing the master variable $\Psi_{\rm ax}$ and axial characteristic coordinate $\rho_{\rm ax}$
\begin{equation}
\Psi_{\rm ax}=\frac{\sqrt{AB}\,{\cal G}_{\rm ax}h_1}
{r({\cal F}{\cal G}_{\rm ax})^{1/4}}\qquad
\frac{\ud\rho_{\rm ax}}{\ud r}=\sqrt{\frac{{\cal F}}{AB{\cal G}_{\rm ax}}}\label{axialmaster}
\end{equation}
yields the single master equation
\begin{equation}
\frac{\ud^2\Psi_{\rm ax}}{\ud\rho_{\rm ax}^2}
+[\omega^2-V_{\rm ax}(r)]\Psi_{\rm ax}=0,\label{axialwave}
\end{equation}
with its effective potential
\begin{align}
V_{\rm ax}={}&\frac{A(L-2){\cal G}_{\rm ax}}{r(r-4\lambda^2B\zeta')}
-\frac{AB{\cal G}_{\rm ax}}{r{\cal F}}
\left(\frac{A'}{2A}+\frac{B'}{2B}-\frac{{\cal F}'}{{\cal F}}\right)
+\frac{2AB{\cal G}_{\rm ax}}{r^2{\cal F}}\nonumber\\
&-\frac{1}{4}\frac{\ud^2\ln({\cal F}{\cal G}_{\rm ax})}{\ud\rho_{\rm ax}^2}
+\frac{1}{16}\left[\frac{\ud\ln({\cal F}{\cal G}_{\rm ax})}{\ud\rho_{\rm ax}}\right]^2.\label{axialpotential}
\end{align}
We check that in the Schwarzschild limit $\phi=0$, having  ${\cal F}={\cal G}_{\rm ax}=1-4\lambda^2B\zeta'/r=1$,  \eq{axialwave} reduces to the Regge--Wheeler equation with potential $V_{\rm RW}=f(r)(L/r^2-6M/r^3)$.
At the event horizon, one finds that  ${\cal F}_H={\cal G}_{{\rm ax},H}=1-2\lambda^2 B'(r_H)\zeta'(r_H)$.
For $\ell=0$, $X_A$ vanishes identically, while  for $\ell=1$, no radiative mode exists and the stationary perturbation of $h_0=r^2\Omega$ obeys the slowly rotating angular-momentum equation
\begin{equation}
\left[r^4\sqrt{\frac{B}{A}}\left(1-\frac{4\lambda^2B\zeta'}{r}\right)\Omega'\right]'=0.\label{slowrot}
\end{equation}

\subsection{Hyperbolicity and its violated region}
\label{sec:pert_hyp}

We  wish to determine the hyperbolic regions for three solution branches by examining the radial and angular characteristic speeds~\cite{Blazquez-Salcedo:2020rhf,Minamitsuji:2024twp,Blazquez-Salcedo:2026gbt}.
From Eqs.~(\ref{axialcoef}), (\ref{radialtimecoefficients}), and (\ref{axialmaster}), the squared radial and angular propagation speeds in the axial sector and the squared radial speed of constrained monopole in the polar sector are
determined as 
\begin{equation}
c_{{\rm ax},r}^2=\frac{AB{\cal G}_{\rm ax}}{\cal F},\qquad
c_{{\rm ax},\Omega}^2=\frac{r{\cal G}_{\rm ax}}{r-4\lambda^2B\zeta'},\qquad
c_{0,r}^2=\frac{p_2}{q_2}.\label{radialspeeds}
\end{equation}
Local hyperbolicity  states in these channels that one requires ${\cal F}>0$, ${\cal G}_{\rm ax}>0$, $1-4\lambda^2B\zeta'/r>0$, and $c_{0,r}^2>0$ everywhere outside the even horizon.
In addition, for the coupled $\ell\ge2$ polar sector,  we extract both the radial characteristic speed $c_{{\rm pol},r}^2$ and the large-$\ell$ angular characteristic speed $c_{{\rm pol},\Omega}^2$ directly from the principal symbol of the coupled polar operator~\cite{Minamitsuji:2024twp,Blazquez-Salcedo:2026gbt}.

The three lower branches in Fig.~\ref{fig:static_branches} and the $\beta=1000/8$ primary branch in Figs.~\ref{fig:static_phi_1000} and \ref{fig:static_charge_1000} satisfy these conditions over the mass ranges considered. On the latter branch ($0.0244\le M/\lambda\le0.0594$), the minima of ${\cal F}$, $c_{{\rm pol},r}^2/(AB)$, and $c_{{\rm pol},\Omega}^2$ are bounded below by $0.825$, $0.657$, and $0.340$, respectively. By contrast, for the weaker octic coupling $\beta=25/8$, hyperbolicity is lost throughout the computed primary--third loop.

At $\beta=100/8$, the primary and third branches are hyperbolic near their common fold at $M_{\max}/\lambda\simeq0.1100$. Moving away from the fold, $c_{{\rm pol},\Omega}^2$ first turns negative near $M/\lambda\simeq0.064$ on the primary branch and near $M/\lambda\simeq0.1097$ ($q\simeq0.179$) on the third branch. Specifically, we point out that  the minimum on the primary branch changes from $0.025$ at $M/\lambda=0.0668$ to $-4.2\times10^{-4}$ at $0.0636$, while on the third branch the zero lies between $q=0.1792$ and $0.1778$  with a minimum of $0.0166$ at $q=0.1807$.

\begin{figure}[!htbp]
\centering
\subfigure[\enspace Primary branch]{\label{fig:prop_a}\includegraphics[width=0.42\textwidth]{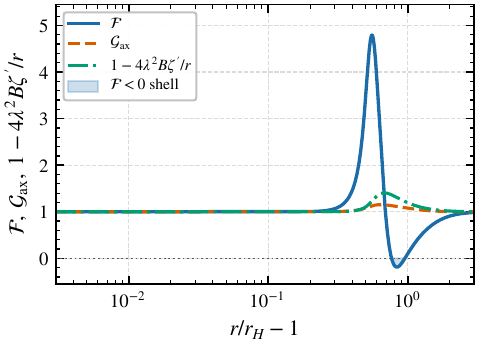}}
\hfill
\subfigure[\enspace Third branch]{\label{fig:prop_b}\includegraphics[width=0.42\textwidth]{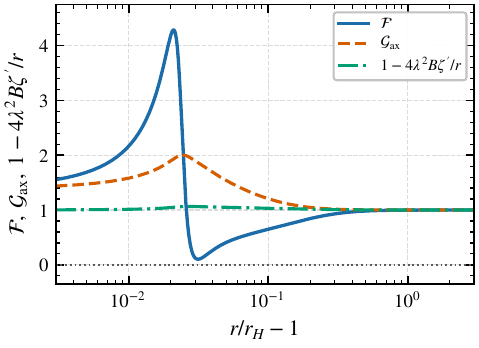}}
\caption{Axial propagation coefficients ${\cal F}$, ${\cal G}_{\rm ax}$, and $1-4\lambda^2B\zeta'/r$ versus $r/r_H-1$ on a logarithmic scale for $\beta=100/8$ and $\lambda=1$. Panel~\protect\subref{fig:prop_a} shows the primary branch with $(M/\lambda,r_H,\phi_H)=(0.0442,0.0778,0.3162)$, and panel~\protect\subref{fig:prop_b} indicates  the third branch with $(0.1069,0.2013,0.2882)$. The shaded interval in panel~\protect\subref{fig:prop_a} represents ${\cal F}<0$, implying  a violation of the hyperbolocity.}\label{fig:prop_axial}
\end{figure}

\begin{figure}[!htbp]
\centering
\subfigure[\enspace Primary branch]{\label{fig:prop_c}\includegraphics[width=0.4\textwidth]{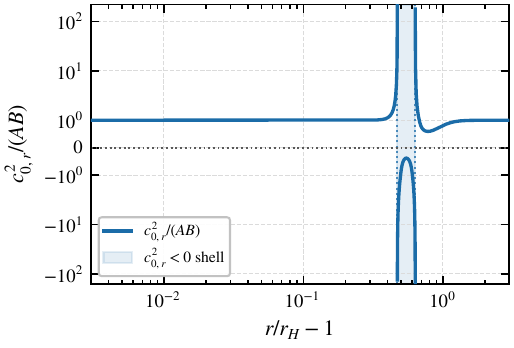}}
\hfill
\subfigure[\enspace Third branch]{\label{fig:prop_d}\includegraphics[width=0.4\textwidth]{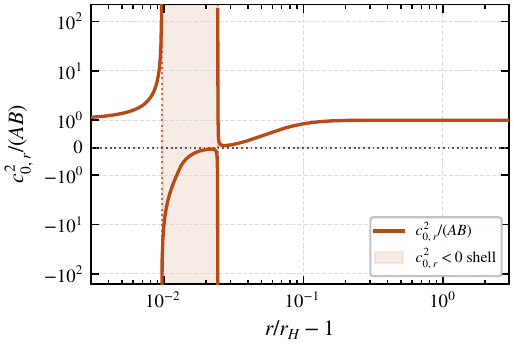}}
\caption{Monopole radial speed squared $c_{0,r}^2/(AB)$ versus $r/r_H-1$ for $\beta=100/8$ and $\lambda=1$. The horizontal axis is logarithmic and the vertical axis uses a symmetric logarithmic scale. Panels~\protect\subref{fig:prop_c} and \protect\subref{fig:prop_d} show the primary ($M/\lambda=0.0442$) and third ($M/\lambda=0.1069$) branches of Fig.~\ref{fig:prop_axial}, respectively. Vertical dotted lines mark the poles at $q_2=0$, at $r/r_H\simeq1.471$ and $1.633$ for the primary branch, and $1.010$ and $1.024$ for  the third branch. The shaded intervals indicate $c_{0,r}^2/(AB)<0$, implying  violation of the hyperbolocity.}\label{fig:prop_radial}
\end{figure}

Getting farther from the fold, $q_2$ develops exterior zeros while $p_2$ remains finite and nonzero, $c_{0,r}^2/(AB)$ has simple poles and becomes negative between them. We find this behavior by considering  $M/\lambda=0.0606$ for the primary branch and $M/\lambda=0.1072$ for the third branch. On the primary branch, ${\cal F}$ is still positive at $M/\lambda=0.0475$ (${\cal F}_{\min}=0.013$) and becomes negative at $M/\lambda=0.0442$. To illustrate the breakdown of hyperbolocity explicitly, the axial coefficients are displayed in Fig.~\ref{fig:prop_axial} for two branches where the monopole speed squared $c_{0,r}^2$  changes sign, violating the hyperbolocity [see Fig.~\ref{fig:prop_radial}]. We note that the  angular speed squared $c_{{\rm ax},\Omega}^2$ is positive because  both ${\cal G}_{\rm ax}$ and $1-4\lambda^2B\zeta'/r$ stay positive for two branches. However, the coefficient ${\cal F}$ reaches $-0.187$ at $r/r_H\simeq1.84$ for the primary solution [see Fig.~\ref{fig:prop_a}], whereas it remains positive for the third branch with a minimum of $0.102$ at $M/\lambda=0.1069$ [see Fig.~\ref{fig:prop_b}].
This implies that $c_{{\rm ax},r}^2<0$, implying a violation of the hyperbolocity. 

\begin{figure}[!htbp]
\centering
\subfigure[\enspace Axial potential $M^2V_{\rm ax}$ ($\ell=2$)]{\label{fig:pot_a}\includegraphics[width=0.47\textwidth]{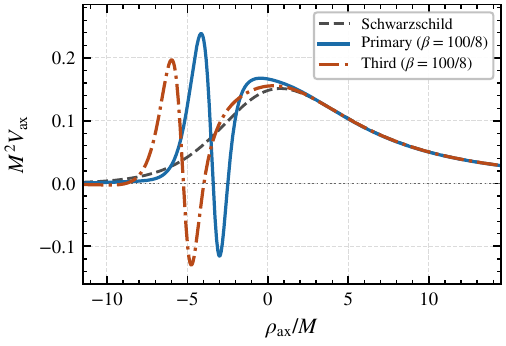}}
\hfill
\subfigure[\enspace Axial potential $M^2V_{\rm ax}$ ($\ell=3$)]{\label{fig:pot_b}\includegraphics[width=0.47\textwidth]{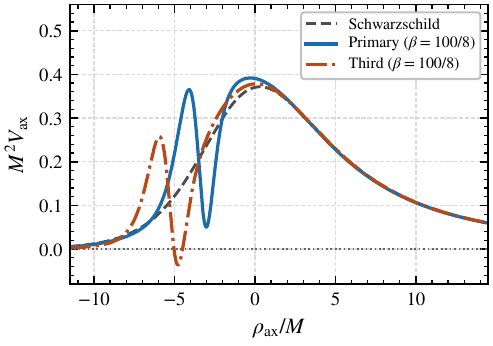}}
\caption{Axial effective potentials $M^2V_{\rm ax}$ in characteristic coordinates $\rho_{\rm ax}/M$ with origin at $r=3M$ for \protect\subref{fig:pot_a} $\ell=2$ and \protect\subref{fig:pot_b} $\ell=3$. Three curves compare Schwarzschild black hole with the primary ($M/\lambda=0.1057$, $r_H/M=1.873$, $q=0.238$) and third ($M/\lambda=0.1098$, $r_H/M=1.885$, $q=0.181$) branches at $\beta=100/8$ and $\lambda=1$.}\label{fig:potentials_axial}
\end{figure}

\begin{figure}[!htbp]
\centering
\includegraphics[width=0.47\textwidth]{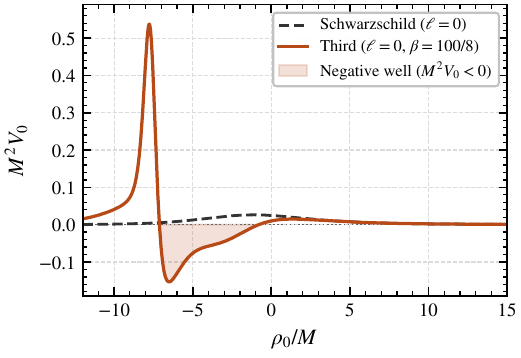}
\caption{Constrained monopole effective potential $M^2V_0$ ($\ell=0$) in characteristic coordinate $\rho_0/M$ with origin at $r=3M$, comparing the third branch  ($M/\lambda=0.1098$, $\beta=100/8$, $\lambda=1$) where it reaches $-0.153$ with Schwarzschild black hole.}\label{fig:potential_monopole}
\end{figure}

Within the hyperbolic region at $\beta=100/8$, the effective potentials govern  scattering and bound-state behavior of the perturbations propagating around scalarzied black holes. Figure~\ref{fig:potentials_axial} compares the axial effective potentials for primary and third branches  with  axial potential  around  Schwarzschild black hole.
In the axial sector [see Figs.~\ref{fig:pot_a} and \ref{fig:pot_b}], the scalarized effective  potentials develop an inner barrier and a trough at $\rho_{\rm ax}/M\in[-7,-2]$ and approach the Regge--Wheeler barrier at larger radii. Raising $\ell$ from $2$ to $3$ lifts the primary potential above zero and leaves a shallow well on the third branch.
Meanwhile, for the constrained monopole of polar sector [Fig.~\ref{fig:potential_monopole}], the potential $M^2V_0$ is negative for $-7.1\lesssim\rho_0/M\lesssim-0.8$, reaching the minimum of $-0.153$ beside an inner barrier of $0.537$. Its bound state will induce  the radial growing mode in Sec.~\ref{sec:res_low}.

\section{Numerical methods and quasinormal spectra}
\label{sec:results}

\subsection{Boundary conditions and numerical methods}
\label{sec:qnm_boundary_methods}

Based on the master (Schr\"odinger-type) equations with effective potentials derived above, we now compute the QNM spectra and radial growth rates. With time dependence $e^{-\ii\omega t}$, we impose purely ingoing waves at the future event horizon and purely outgoing waves at spatial infinity. For a nonextremal black hole with surface gravity $\kappa$, the axial characteristic coordinate behaves as
\begin{equation}
\rho_{\rm ax}\sim \frac{1}{2\kappa}\ln\!\left(\frac{r-r_H}{r_H}\right),
\qquad
\kappa=\frac12\sqrt{A'(r_H)B'(r_H)},
\qquad r\to r_H.
\label{axial_near_horizon}
\end{equation}
From the polar indicial equations, we obtain the same ingoing phase. Therefore,  both parities have the radial phase factors
\begin{equation}
\left(\frac{r-r_H}{r_H}\right)^{-\ii\omega/(2\kappa)}
\quad (r\to r_H),\qquad
e^{\ii\omega r}\left(\frac{r}{M}\right)^{2\ii M\omega}
\quad (r\to\infty)\label{qboundary}
\end{equation}
with algebraic prefactors being specific to each field amplitude.

In direct integration (DI), we match the solutions integrated from the two boundaries, whereas in the Chebyshev pseudospectral (PS) method, we factor out the endpoint behavior and solve the resulting eigenvalue problem on a compact radial interval. The two methods are described  in Appendix~\ref{sec:methods} and their numerical convergence is verified by varying the expansion orders, matching radii, and Chebyshev grid sizes. We quote frequencies as $M\omega$, with superscripts $-$ and $+$ for axial and polar modes and evaluate the relative percentage difference between the DI and PS frequencies via
\begin{equation}
\varepsilon_2=\frac{|M\omega_{\rm PS}-M\omega_{\rm DI}|}{|M\omega_{\rm PS}|}\times 100\%.\label{eps2def}
\end{equation}

From now on, we describe $\ell=0,1$ polar modes separately and  $\ell=2$ polar and axial modes for three branches.
\subsection{Monopole spectrum \texorpdfstring{($\ell=0$)}{(ell = 0)}}
\label{sec:res_low}

\begin{figure}[!htbp]
\centering
\subfigure[\enspace Lower branches]{\label{fig:rad_a}\includegraphics[width=0.4\textwidth]{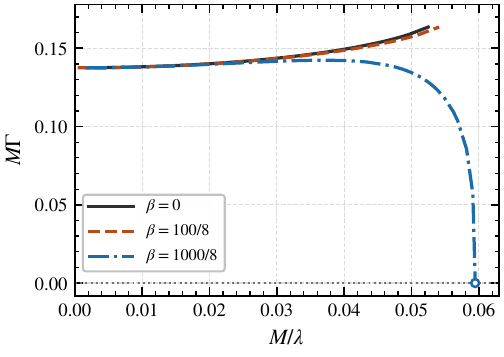}}
\hfill
\subfigure[\enspace Third branch ($\beta=100/8$)]{\label{fig:rad_b}\includegraphics[width=0.4\textwidth]{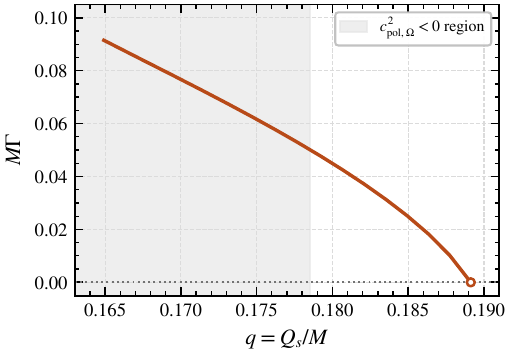}}
\caption{Monopole growth rates $M\Gamma$. \protect\subref{fig:rad_a}~Lower branches versus $M/\lambda$, with solid, dashed, and dash-dotted curves for $\beta=0$, $100/8$, and $1000/8$, respectively. The open circle marks the connected lower--primary fold at $M_{\max}/\lambda\simeq0.0594$.
In \protect\subref{fig:rad_b}, the solid orange curve gives $M\Gamma$ versus $q=Q_s/M$ on the part of the $\beta=100/8$ third branch where the monopole equation is hyperbolic.The open circle marks the primary-third fold at $q\simeq0.1891$, and the gray shading indicates $c_{{\rm pol},\Omega}^2<0$.}\label{fig:radial}
\end{figure}

The monopole master equation \eq{radialtimemaster} governs a single scalar degree of freedom (DOF) after elimination of the  metric constraints.
Figure~\ref{fig:radial} displays the purely imaginary growing roots $\omega=\ii\Gamma$ ($\Gamma>0$) along the lower branch and along the monopole-hyperbolic segment of the  third branch for $\beta=100/8$.  In contrast, we find no growing monopole on the hyperbolic portions of the primary branches  for $\beta=100/8$ and $1000/8$.
As $M/\lambda\to0$, $\lambda\phi_H/M$ stays in order unity and $M\Gamma$ approaches $0.1375$ for all three  $\beta$ [see Fig.~\ref{fig:rad_a}].
For $\beta=0$ and $100/8$, $M\Gamma$ increases toward the $\Delta_H=0$ endpoint, whereas for $\beta=1000/8$, it reaches a maximum and then falls to zero at the lower--primary fold ($M_{\max}/\lambda\simeq0.0594$), where radial stability changes between the two branches.

On the $\beta=100/8$ third branch in Fig.~\ref{fig:static_charge}, the mass varies over a narrow interval ($0.1086\lesssim M/\lambda\lesssim0.1100$) where $c_{0,r}^2>0$. We therefore plot $M\Gamma$ as a function of the scalar charge ratio $q=Q_s/M$ in Fig.~\ref{fig:rad_b}.
The growth rate vanishes at the primary--third fold ($q\simeq0.1891$) and increases as $q$ decreases. The shaded region at $q<0.1785$ has $c_{{\rm pol},\Omega}^2<0$, while the monopole equation remains hyperbolic down to $q\simeq0.165$.
For $\omega=\ii\Gamma$, both radial factors in \eq{qboundary} decay at their respective endpoints; therefore, the growing mode corresponds to a bound state with $\omega^2=-\Gamma^2$ in the potential well shown in Fig.~\ref{fig:potential_monopole}.

In Table~\ref{tab:method_low}, we compare DI and PS frequencies for damped and growing polar-monopoles using \eq{eps2def}. Consequently , we find that the primary branch is stable against a polar-monopole mode, while the lower and third branches may be unstable against a polar-monopole mode. Also, Table~\ref{tab:growth} shows the corresponding growth times for growing modes.  For  the lower branch with $\beta=1000/8$, $t_g/M$ increases from $7.41$ at $M/\lambda=0.0497$ to $17.52$ at $M/\lambda=0.0591$ as the fold is approached.
 
\begin{table}[!htbp]
\caption{Direct-integration (DI) and pseudospectral (PS) frequencies for the polar-monopole ($\ell=0$). Here, L, P, and T denote the lower, primary, and third branches. Schwarzschild black hole  takes zero scalar charge ($q=0$). $\varepsilon_2$ are computed from the unrounded frequencies.}\label{tab:method_low}
\centering
\footnotesize
\setlength{\tabcolsep}{3.4pt}
\begin{tabular}{|c|c|c|c|c|c|c|c|}
\hline
Sector & $\beta$ & Br. & $M/\lambda$ & $q$ & $M\omega_{\rm DI}$ & $M\omega_{\rm PS}$ & $\varepsilon_2$ \\
\hline
\multirow{3}{*}{$\ell=0$ damped}
 & -- & -- & -- & $0.00000$ & $0.1104549-0.1048957\ii$ & $0.1104549-0.1048957\ii$ & $9.7\times10^{-7}\%$ \\
 & $100/8$ & $\mathrm{P}$ & $0.10572$ & $0.23815$ & $0.1114811-0.0603097\ii$ & $0.1114807-0.0603096\ii$ & $3.8\times10^{-4}\%$ \\
 & $1000/8$ & $\mathrm{P}$ & $0.05123$ & $0.18265$ & $0.1401563-0.1107075\ii$ & $0.1401562-0.1107075\ii$ & $3.9\times10^{-5}\%$ \\
\hline
\multirow{3}{*}{$\ell=0$ growing}
 & $0$ & $\mathrm{L}$ & $0.05061$ & $0.07128$ & $0.1603340\ii$ & $0.1603340\ii$ & $3.7\times10^{-9}\%$ \\
 & $100/8$ & $\mathrm{L}$ & $0.04380$ & $0.06342$ & $0.1514659\ii$ & $0.1514659\ii$ & $3.8\times10^{-9}\%$ \\
 & $100/8$ & $\mathrm{T}$ & $0.10981$ & $0.18069$ & $0.0424640\ii$ & $0.0424640\ii$ & $2.7\times10^{-6}\%$ \\
\hline
\end{tabular}
\end{table}

\begin{table}[!htbp]
\caption{Growth rates ($M\Gamma$) and e-folding times ($t_g/M$) of the polar-monopole mode for the lower (L) and third (T) branches. The time $t_g/M$ is computed from  the unrounded values of $M\Gamma$.}\label{tab:growth}
\centering
\footnotesize
\setlength{\tabcolsep}{5.5pt}
\begin{tabular}{|c|c|c|c|c|c|}
\hline
$\beta$ & Branch & $M/\lambda$ & $q$ & $M\Gamma$ & $t_g/M$ \\
\hline
$0$      & $\mathrm{L}$ & $0.05061$ & $0.07128$ & $0.1603340$ & $6.23698$ \\
$100/8$  & $\mathrm{L}$ & $0.04380$ & $0.06342$ & $0.1514659$ & $6.60214$ \\
$100/8$  & $\mathrm{T}$ & $0.10981$ & $0.18069$ & $0.0424640$ & $23.54935$ \\
$1000/8$ & $\mathrm{L}$ & $0.04972$ & $0.07683$ & $0.1349600$ & $7.40960$ \\
$1000/8$ & $\mathrm{L}$ & $0.05910$ & $0.11046$ & $0.0570768$ & $17.52024$ \\
\hline
\end{tabular}
\end{table}

\begin{figure}[!htbp]
\centering
\subfigure[\enspace Lower branch, $\mathrm{Re}(M\omega)$]{\label{fig:low0_a}\includegraphics[width=\spectrumpanelwidth]{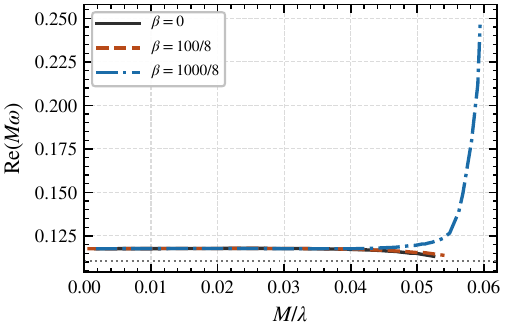}}
\hfill
\subfigure[\enspace Lower branch, $-\mathrm{Im}(M\omega)$]{\label{fig:low0_b}\includegraphics[width=\spectrumpanelwidth]{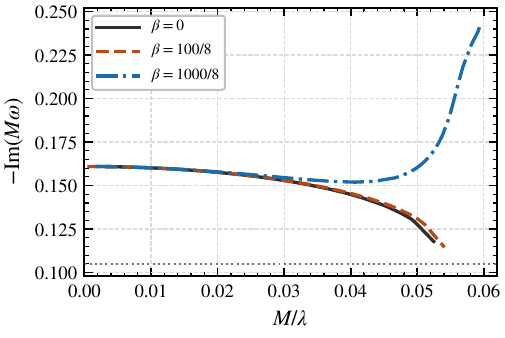}}
\par\smallskip
\subfigure[\enspace Primary branch, $\mathrm{Re}(M\omega)$]{\label{fig:low0_c}\includegraphics[width=\spectrumpanelwidth]{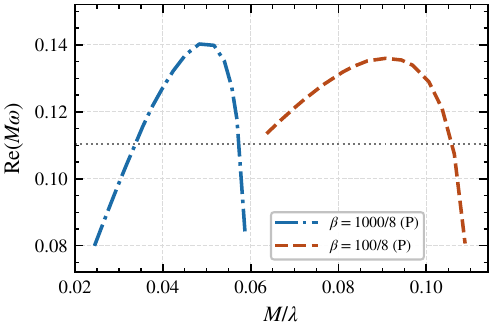}}
\hfill
\subfigure[\enspace Primary branch, $-\mathrm{Im}(M\omega)$]{\label{fig:low0_d}\includegraphics[width=\spectrumpanelwidth]{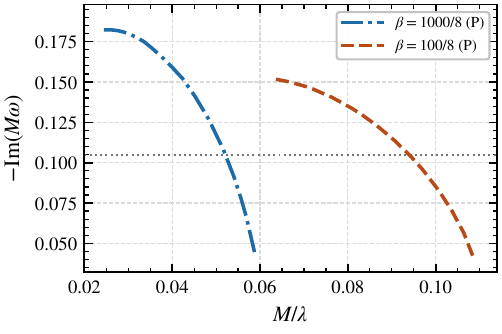}}
\caption{Damped polar-monopole ($\ell=0$) QNM frequencies versus $M/\lambda$. Panels~\protect\subref{fig:low0_a} and \protect\subref{fig:low0_b} show the lower branch for $\beta=0$, $100/8$, and $1000/8$ as solid, dashed, and dash-dotted curves, respectively. Panels~\protect\subref{fig:low0_c} and \protect\subref{fig:low0_d} show the primary branch  at $\beta=100/8$ and $1000/8$. Dotted lines indicate the Schwarzschild scalar-monopole QNM frequency $M\omega_0=0.1105-0.1049\ii$.}\label{fig:low0}
\end{figure}

Even for finding the purely growing mode in the lower branch, the polar-monopole operator may  support damped  QNMs (see Fig.~\ref{fig:low0}).
For the lower branch with three $\beta$ [Figs.~\ref{fig:low0_a} and \ref{fig:low0_b}], the damped mode approaches $M\omega_0\simeq0.1177-0.1610\ii$ as $M/\lambda\to0$  with the damping exceeding the Schwarzschild value of $0.1105-0.1049\ii$.
Near the high-mass endpoints of the lower branch with $\beta=0$ and $100/8$, both $\mathrm{Re}(M\omega_0)$ and $-\mathrm{Im}(M\omega_0)$ decrease. In contrast, for $\beta=1000/8$, both increase to $M\omega_0\simeq0.2475-0.2403\ii$ at the fold, and the monopole mode continues onto the primary branch as an overtone.
For the primary branch [Figs.~\ref{fig:low0_c} and \ref{fig:low0_d}], near the radial zero mode at each fold there exists a weakly damped fundamental with $M\omega_0\simeq0.0830-0.0443\ii$ at $\beta=1000/8$ and $0.0806-0.0395\ii$ at $\beta=100/8$. Its damping rate increases monotonically as $M/\lambda$ decreases from the fold and crosses the Schwarzschild value near $M/\lambda\simeq0.052$ and $0.094$, respectively.

Because the damped QNM frequencies are found for lower branch, we  do not confirm  the instability issue of lower branch  determined by purely growing modes.  However, we confirm  the stability issue of primary branch  determined by the previous DI and PS analysis. Also, we confirm from Fig. 5 the instability  of third branch  determined by the previous DI and PS analysis.

\FloatBarrier

\subsection{Dipole modes \texorpdfstring{($\ell=1$)}{(ell = 1)}}
\label{sec:res_dipole}

\begin{figure}[!htbp]
\centering
\subfigure[\enspace Lower branch, $\mathrm{Re}(M\omega)$]{\label{fig:low1_a}\includegraphics[width=\spectrumpanelwidth]{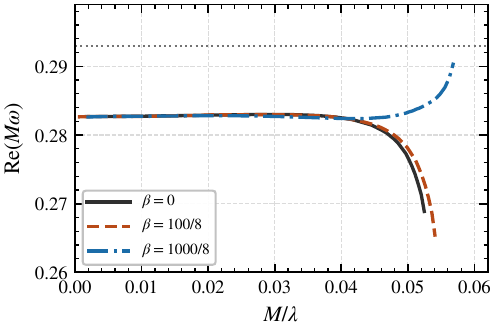}}
\hfill
\subfigure[\enspace Lower branch, $-\mathrm{Im}(M\omega)$]{\label{fig:low1_b}\includegraphics[width=\spectrumpanelwidth]{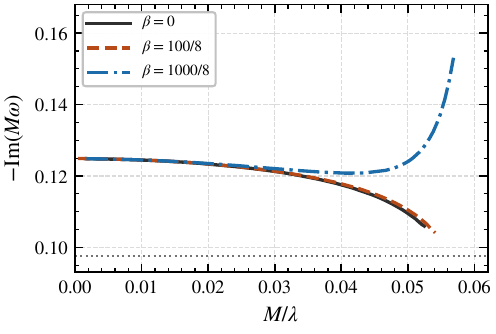}}
\par\smallskip
\subfigure[\enspace Primary and third branches, $\mathrm{Re}(M\omega)$]{\label{fig:low1_c}\includegraphics[width=\spectrumpanelwidth]{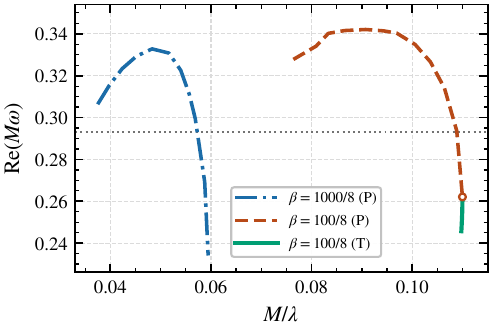}}
\hfill
\subfigure[\enspace Primary and third branches, $-\mathrm{Im}(M\omega)$]{\label{fig:low1_d}\includegraphics[width=\spectrumpanelwidth]{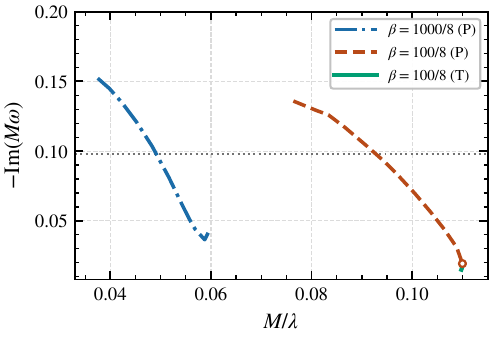}}
\caption{Polar-dipole ($\ell=1$) QNM frequencies versus $M/\lambda$. Panels~\protect\subref{fig:low1_a} and \protect\subref{fig:low1_b} show the lower branch (L) for $\beta=0$, $100/8$, and $1000/8$ as solid, dashed, and dash-dotted curves, respectively. Panels~\protect\subref{fig:low1_c} and \protect\subref{fig:low1_d} show the primary (P) and third (T) branches. For $\beta=100/8$, the dashed orange and solid green curves correspond to the primary and third branches, respectively, and the open circle denotes their fold. Dotted lines mark the Schwarzschild dipole frequency of $M\omega_1=0.2929-0.0977\ii$ as a reference.}\label{fig:low1}
\end{figure}

The polar-dipole carries  a single  scalar DOF  coupled to constrained metric amplitudes.
Figure~\ref{fig:low1} shows its QNM  frequency as a function of $M/\lambda$ together with the Schwarzschild one [$M\omega_1=0.2929-0.0977\ii$]~\cite{Berti:2009kk,Konoplya:2011qq}.
As $M/\lambda\to0$, all three lower branches converge toward $M\omega_1\simeq0.2827-0.1248\ii$ [see Figs.~\ref{fig:low1_a} and \ref{fig:low1_b}].
At $\beta=1000/8$, where the lower and primary branches meet at $M/\lambda\simeq0.0594$, the dipole frequency near $M/\lambda=0.051$ is given by  $0.3315-0.0841\ii$ for the primary branch and  $0.283-0.123\ii$ for the lower branch [Figs.~\ref{fig:low1_c} and \ref{fig:low1_d}].

Near both folds in Figs.~\ref{fig:low1_c} and \ref{fig:low1_d}, the dipole for primary branch  decays more slowly than  those for Schwarzschild and  lower branches. Specifically, at $\beta=100/8$, the damping time of the primary branch with $q=0.238$ ($M/\lambda=0.1057$) is $2.46$ times that of the lower branch solution with $q=0.0634$ ($M/\lambda=0.0438$).
For the third branch with $\beta=100/8$, the nonradial spectra are restricted to the case  $q\gtrsim0.179$ ($M/\lambda\gtrsim0.1097$), whose hyperbolocity is fine ($c_{{\rm pol},\Omega}^2>0$). On this part of the third branch,  the dipole mode is weakly damped.  At $q=0.181$ ($M/\lambda=0.1098$), its decay time $\tau_1/M=63.8$ exceeds the monopole radial growth time $t_g/M=23.55$ on the same black hole by a factor of $2.7$.
As is shown in Table~\ref{tab:method_dipole}, we find that the DI and PS dipole frequencies agree up to $1.3\times10^{-2}\%$.

\begin{table}[!htbp]
\caption{DI and PS frequencies for the polar-dipole mode ($\ell=1$). L, P, and T denote the lower, primary, and third branches. Schwarzschild case is on the top with $q=0$.  $\varepsilon_2$ are computed from unrounded frequencies.}\label{tab:method_dipole}
\centering
\footnotesize
\setlength{\tabcolsep}{3.4pt}
\begin{tabular}{|c|c|c|c|c|c|c|c|}
\hline
Sector & $\beta$ & Br. & $M/\lambda$ & $q$ & $M\omega_{\rm DI}$ & $M\omega_{\rm PS}$ & $\varepsilon_2$ \\
\hline
\multirow{6}{*}{$\ell=1$ dipole}
 & -- & -- & -- & $0.00000$ & $0.2929361-0.0976600\ii$ & $0.2929361-0.0976600\ii$ & $7.5\times10^{-8}\%$ \\
 & $0$ & $\mathrm{L}$ & $0.05061$ & $0.07128$ & $0.2754636-0.1087538\ii$ & $0.2754339-0.1087314\ii$ & $1.3\times10^{-2}\%$ \\
 & $100/8$ & $\mathrm{L}$ & $0.04380$ & $0.06342$ & $0.2818250-0.1157618\ii$ & $0.2818174-0.1157569\ii$ & $3.0\times10^{-3}\%$ \\
 & $100/8$ & $\mathrm{P}$ & $0.10572$ & $0.23815$ & $0.3177613-0.0469690\ii$ & $0.3177498-0.0469761\ii$ & $4.2\times10^{-3}\%$ \\
 & $100/8$ & $\mathrm{T}$ & $0.10981$ & $0.18069$ & $0.2482839-0.0156757\ii$ & $0.2482863-0.0156746\ii$ & $1.0\times10^{-3}\%$ \\
 & $1000/8$ & $\mathrm{P}$ & $0.05123$ & $0.18265$ & $0.3315321-0.0841182\ii$ & $0.3315323-0.0841195\ii$ & $3.8\times10^{-4}\%$ \\
\hline
\end{tabular}
\end{table}

\FloatBarrier
We find from Fig. 8 and Table III that all three branches are stable against polar-dipole perturbations because they all possess  damped QNM frequencies. 
\subsection{Quadrupole modes \texorpdfstring{($\ell=2$)}{(ell = 2)}}

\subsubsection{Polar sector}
\label{sec:res_polar}

\begin{figure}[!htbp]
\centering
\subfigure[\enspace Lower branch, $\mathrm{Re}(M\omega)$]{\label{fig:quadg_a}\includegraphics[width=\spectrumpanelwidth]{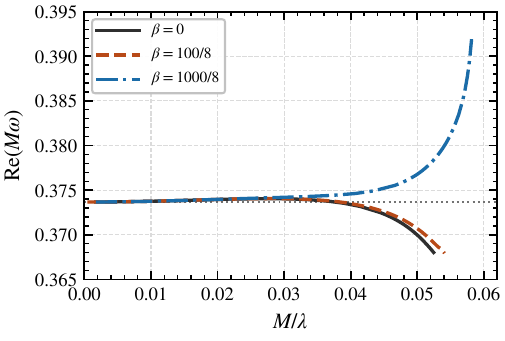}}
\hfill
\subfigure[\enspace Lower branch, $-\mathrm{Im}(M\omega)$]{\label{fig:quadg_b}\includegraphics[width=\spectrumpanelwidth]{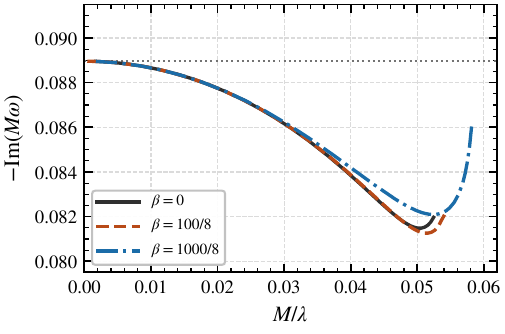}}
\par\smallskip
\subfigure[\enspace Primary and third branches, $\mathrm{Re}(M\omega)$]{\label{fig:quadg_c}\includegraphics[width=\spectrumpanelwidth]{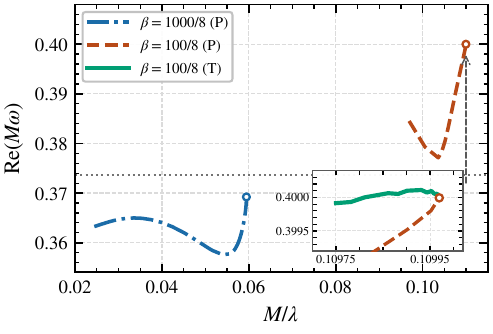}}
\hfill
\subfigure[\enspace Primary and third branches, $-\mathrm{Im}(M\omega)$]{\label{fig:quadg_d}\includegraphics[width=\spectrumpanelwidth]{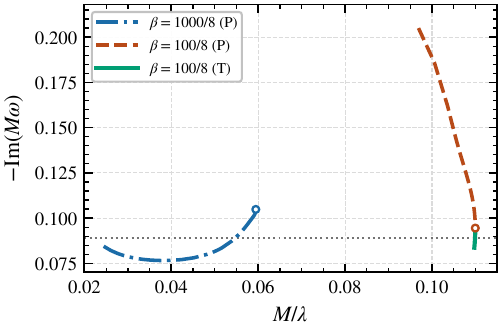}}
\caption{Polar G-led  quadrupole ($\ell=2$) frequencies versus $M/\lambda$ for $\beta=0,100/8,1000/8$: top row \protect\subref{fig:quadg_a} and \protect\subref{fig:quadg_b}, lower branch; bottom row \protect\subref{fig:quadg_c} and \protect\subref{fig:quadg_d}, primary and (angularly hyperbolic) third branches [inset in \protect\subref{fig:quadg_c} enlarges the fold region for $\beta=100/8$]. Open circles mark the primary fold modes at $M_{\max}/\lambda\simeq0.0594$ ($\beta=1000/8$) and $0.1100$ ($\beta=100/8$), and dotted lines represent Schwarzschild frequency [$M\omega_2=0.3737-0.0890\ii$].}\label{fig:quad_g}
\end{figure}

\begin{figure}[!htbp]
\centering
\subfigure[\enspace Lower branches, $\mathrm{Re}(M\omega)$]{\label{fig:quads_a}\includegraphics[width=\spectrumpanelwidth]{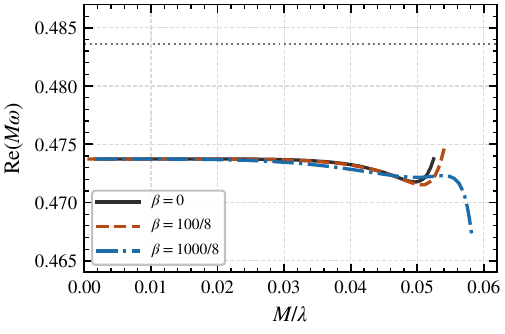}}
\hfill
\subfigure[\enspace Lower branches, $-\mathrm{Im}(M\omega)$]{\label{fig:quads_b}\includegraphics[width=\spectrumpanelwidth]{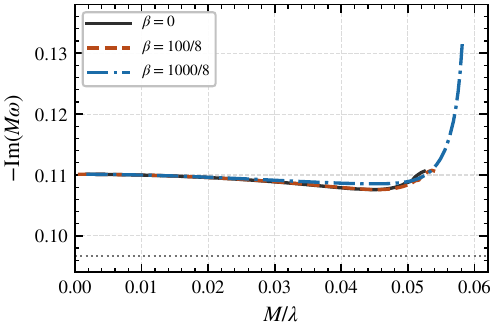}}
\par\smallskip
\subfigure[\enspace Primary and third branches, $\mathrm{Re}(M\omega)$]{\label{fig:quads_c}\includegraphics[width=\spectrumpanelwidth]{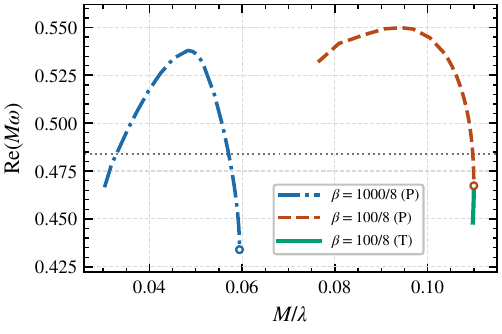}}
\hfill
\subfigure[\enspace Primary and third branches, $-\mathrm{Im}(M\omega)$]{\label{fig:quads_d}\includegraphics[width=\spectrumpanelwidth]{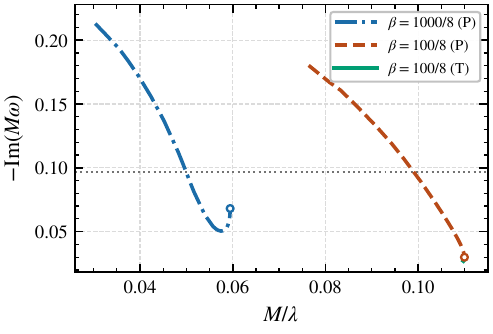}}
\caption{Polar scalar-led quadrupole ($\ell=2$) frequencies versus $M/\lambda$ for $\beta=0,100/8,1000/8$: top row \protect\subref{fig:quads_a} and \protect\subref{fig:quads_b}, lower branch; bottom row \protect\subref{fig:quads_c} and \protect\subref{fig:quads_d}, primary and (angularly hyperbolic) third branches. Open circles mark the primary fold modes, while dotted lines mark the Schwarzschild  scalar-led frequency ($0.4836-0.0968\ii$) as a reference.}\label{fig:quad_s}
\end{figure}

The  gravitational (G)-led and scalar-led refer to the Zerilli and  scalar channels for Schwarzschild black hole, respectively. Both polar-quadrupole mode involves metric and scalar oscillations on the scalarized black hole background  and their spectra versus $M/\lambda$ are displayed in Figs.~\ref{fig:quad_g} and \ref{fig:quad_s}.
As $M/\lambda\to0$ for the lower branch [see Figs.~\ref{fig:quadg_a}, \ref{fig:quadg_b}, \ref{fig:quads_a}, and \ref{fig:quads_b}], the gravitational-led mode approaches the Schwarzschild quadrupole [$M\omega_2=0.3737-0.0890\ii$], while the scalar-led mode approaches $M\omega_{2,{\rm s}}^+\simeq0.4737-0.1101\ii$.  The difference from the Schwarzschild scalar-led frequency [$0.4836-0.0968\ii$] reflects the presence of $\lambda\phi_H/M$-term in this limit.

At $\beta=1000/8$ [Figs.~\ref{fig:quadg_c}, \ref{fig:quadg_d}, \ref{fig:quads_c}, and \ref{fig:quads_d}], we read off  the primary G-led mode over $0.0244\le M/\lambda\le0.0594$ and the scalar-led mode over $0.0303\le M/\lambda\le0.0594$.
In the interval $M/\lambda\simeq0.0590\text{--}0.0594$, the lower G-led mode acquires a large scalar component and connects to the primary scalar-led frequency ($M\omega\simeq0.4339-0.0681\ii$ at the fold). Meanwhile, a more strongly damped mode becomes the primary G-led frequency ($M\omega\simeq0.3692-0.1048\ii$ at the fold), and the  scalar-led mode for small mass continues as a scalar overtone.
The lower branch curves in Figs.~\ref{fig:quad_g} and \ref{fig:quad_s} stop at $M/\lambda=0.0582$, before the exchange of mode character and the open circles mark the primary modes at the fold.
Away from the fold, the  primary G-led mode for$\beta=1000/8$  reaches minima of $0.3578$ in $\mathrm{Re}(M\omega)$ and $0.0769$ in $-\mathrm{Im}(M\omega)$, both below their Schwarzschild values.  In contrast, the scalar-led oscillation frequency peaks at $0.5378$  and its damping rate increases monotonically toward smaller mass.

At $\beta=100/8$, the primary G-led mode has its frequency $M\omega=0.4000-0.0945\ii$ at the fold ($M/\lambda=0.1100$). Toward smaller mass, the damping rate increases rapidly, reaching $M\omega=0.3845-0.2050\ii$ at $M/\lambda=0.0969$, which is about $2.3$ times the Schwarzschild frequency.
At $M/\lambda=0.1057$ ($q=0.238$), the G-led damping rate ($0.1421$) is more than twice the scalar-led rate ($0.0614$, see Table~\ref{tab:method_polar_quad}).
For  the third branch at $q=0.181$ ($M/\lambda=0.1098$), the scalar-led quadrupole decays on $\tau_s/M=36.5$, again slower than the radial growth time $t_g/M=23.55$.
Finally, we check that  the ten DI and PS frequency pairs in Table~\ref{tab:method_polar_quad} agree up to $1.4\times10^{-3}\%$ (and within $7.0\times10^{-5}\%$ on every primary and third solution).

\begin{table}[!htbp]
\caption{DI and PS frequencies of  polar  G-led and scalar-led quadrupoles for five $q$-scalarized  black hole solutions at $\beta=0$, $100/8$, and $1000/8$. L, P, and T denote the lower, primary, and third branches.
$\varepsilon_2$ are computed from unrounded frequencies.}\label{tab:method_polar_quad}
\centering
\footnotesize
\setlength{\tabcolsep}{2.1pt}
\begin{tabular}{|c|c|c|c|c|c|c|c|}
\hline
Sector & $\beta$ & Br. & $M/\lambda$ & $q$ & $M\omega_{\rm DI}$ & $M\omega_{\rm PS}$ & $\varepsilon_2$ \\
\hline
\multirow{5}{*}{$\ell=2$ polar G-led}
 & $0$      & $\mathrm{L}$ & $0.05061$ & $0.07128$ & $0.3695495-0.0814868\ii$ & $0.3695495-0.0814868\ii$ & $5.6\times10^{-6}\%$ \\
 & $100/8$  & $\mathrm{P}$ & $0.10572$ & $0.23815$ & $0.3825136-0.1421058\ii$ & $0.3825134-0.1421059\ii$ & $4.5\times10^{-5}\%$ \\
 & $100/8$  & $\mathrm{T}$ & $0.10981$ & $0.18069$ & $0.3999670-0.0854876\ii$ & $0.3999667-0.0854876\ii$ & $7.0\times10^{-5}\%$ \\
 & $1000/8$ & $\mathrm{L}$ & $0.05061$ & $0.07865$ & $0.3771067-0.0821904\ii$ & $0.3771067-0.0821904\ii$ & $8.0\times10^{-7}\%$ \\
 & $1000/8$ & $\mathrm{P}$ & $0.05123$ & $0.18265$ & $0.3586313-0.0830523\ii$ & $0.3586313-0.0830523\ii$ & $3.1\times10^{-7}\%$ \\
\hline
\multirow{5}{*}{$\ell=2$ polar scalar-led}
 & $0$      & $\mathrm{L}$ & $0.05061$ & $0.07128$ & $0.4718946-0.1093092\ii$ & $0.4718900-0.1093039\ii$ & $1.4\times10^{-3}\%$ \\
 & $100/8$  & $\mathrm{P}$ & $0.10572$ & $0.23815$ & $0.5274983-0.0614249\ii$ & $0.5274983-0.0614249\ii$ & $2.7\times10^{-6}\%$ \\
 & $100/8$  & $\mathrm{T}$ & $0.10981$ & $0.18069$ & $0.4511373-0.0274190\ii$ & $0.4511373-0.0274190\ii$ & $5.3\times10^{-6}\%$ \\
 & $1000/8$ & $\mathrm{L}$ & $0.05061$ & $0.07865$ & $0.4721746-0.1090781\ii$ & $0.4721748-0.1090780\ii$ & $5.5\times10^{-5}\%$ \\
 & $1000/8$ & $\mathrm{P}$ & $0.05123$ & $0.18265$ & $0.5325578-0.0848414\ii$ & $0.5325578-0.0848414\ii$ & $3.5\times10^{-6}\%$ \\
\hline
\end{tabular}
\end{table}

\FloatBarrier
We observe  from Figs. 9 and 10 and Table IV that all three branches of L,P,T are stable against polar-quadruple perturbations because they all possess  damped QNM frequencies. 

\subsubsection{Axial sector}
\label{sec:res_axial}
\begin{figure}[!htbp]
\centering
\subfigure[\enspace Lower branch, $\mathrm{Re}(M\omega)$]{\label{fig:axial_a}\includegraphics[width=\spectrumpanelwidth]{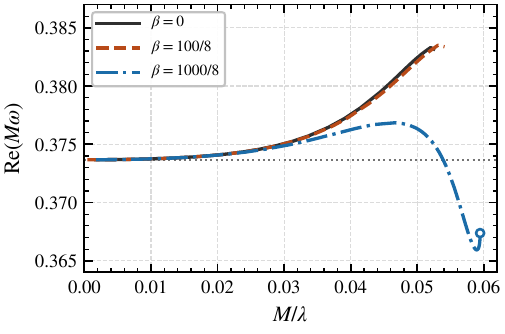}}
\hfill
\subfigure[\enspace Lower branch, $-\mathrm{Im}(M\omega)$]{\label{fig:axial_b}\includegraphics[width=\spectrumpanelwidth]{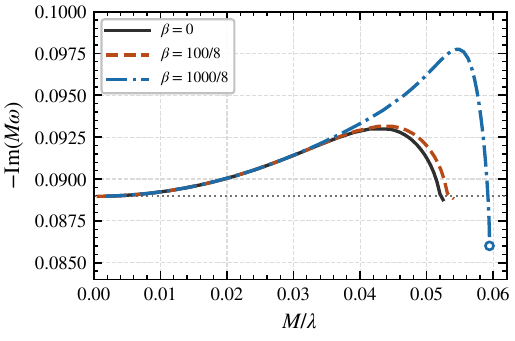}}
\par\smallskip
\subfigure[\enspace Primary and third branches, $\mathrm{Re}(M\omega)$]{\label{fig:axial_c}\includegraphics[width=\spectrumpanelwidth]{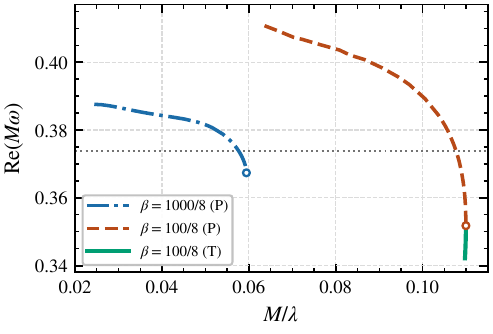}}
\hfill
\subfigure[\enspace Primary and third branches, $-\mathrm{Im}(M\omega)$]{\label{fig:axial_d}\includegraphics[width=\spectrumpanelwidth]{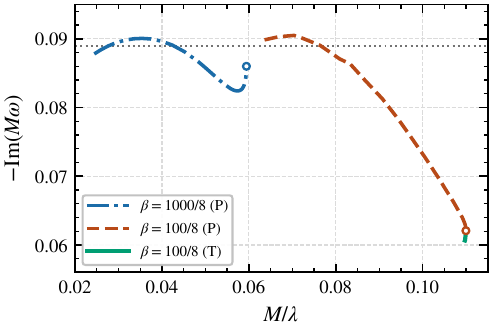}}
\caption{Axial quadrupole ($\ell=2$) frequencies versus $M/\lambda$ for $\beta=0,100/8,1000/8$: top row \protect\subref{fig:axial_a} and \protect\subref{fig:axial_b}, lower branch; bottom row \protect\subref{fig:axial_c} and \protect\subref{fig:axial_d}, primary and (angularly hyperbolic) third branches. Open circles mark the connected fold for  $\beta=1000/8$ (shown on both rows) and the primary--third fold for $\beta=100/8$ (bottom row), whereas  dotted lines denotes  Schwarzschild frequency ($M\omega_2^-=0.3737-0.0890\ii$) for a reference.}\label{fig:axial}
\end{figure}

We now compute QNM frequencies for axial sector.
Since the axial sector involves only a single gravitational master equation \eq{axialwave}, its fundamental mode connects continuously without mode exchange across both the lower--primary fold for  $\beta=1000/8$ ($M\omega_2^-=0.3674-0.0860\ii$ at $M/\lambda=0.0594$) and the  primary--third fold for $\beta=100/8$ ($M\omega_2^-=0.3518-0.0621\ii$ at $M/\lambda=0.1100$).
In Figure~\ref{fig:axial}, we  compare the axial-quadrupole spectra with  the Schwarzschild reference [$M\omega_2^-=0.3737-0.0890\ii$].
For $M/\lambda\lesssim0.03$ on the lower branch [Figs.~\ref{fig:axial_a} and \ref{fig:axial_b}], the frequencies stay close to the Schwarzschild value, after which the damping rates increase with mass. Specifically, at $\beta=1000/8$, $-\mathrm{Im}(M\omega_2^-)$ reaches $0.0977$ for the lower branch and decreases to $0.0860$ at the fold.
 For the  primary branch with $\beta=1000/8$ [Figs.~\ref{fig:axial_c} and \ref{fig:axial_d}], $\mathrm{Re}(M\omega_2^-)$ increases toward smaller masses and reaches $0.3879$ at $M/\lambda=0.0244$, while $-\mathrm{Im}(M\omega_2^-)$ lies between $0.0825$ and $0.0901$.
Similarly, for the primary branch with $\beta=100/8$, $\mathrm{Re}(M\omega_2^-)$ increases monotonically from $0.3518$ at the fold to $0.4107$ at $M/\lambda=0.0636$, while $-\mathrm{Im}(M\omega_2^-)$ rises from $0.0621$, crosses the Schwarzschild rate $0.0890$ near $M/\lambda\simeq0.0765$, and reaches a maximum of $0.0905$ near $M/\lambda\simeq0.0704$.
Table~\ref{tab:method_axial_quad} shows  the axial frequencies for Schwarzschild and the five ($q$)-scalarized black hole solutions appeared in Table IV, showing that DI and PS agree to better than $2.7\times10^{-6}\%$ throughout.

\begin{table}[!htbp]
\caption{Axial quadrupole ($\ell=2$) frequencies from DI and PS for Schwarzschild and the same five scalarized backgrounds listed in Table~\ref{tab:method_polar_quad}. Schwarzschild case is on the top with $q=0$. Values of $\varepsilon_2$ are computed from unrounded frequencies.}\label{tab:method_axial_quad}
\centering
\footnotesize
\setlength{\tabcolsep}{3.0pt}
\begin{tabular}{|c|c|c|c|c|c|c|c|}
\hline
Sector & $\beta$ & Br. & $M/\lambda$ & $q$ & $M\omega_{\rm DI}$ & $M\omega_{\rm PS}$ & $\varepsilon_2$ \\
\hline
\multirow{6}{*}{$\ell=2$ axial}
 & -- & -- & -- & $0.00000$ & $0.3736717-0.0889623\ii$ & $0.3736717-0.0889623\ii$ & $2.1\times10^{-9}\%$ \\
 & $0$      & $\mathrm{L}$ & $0.05061$ & $0.07128$ & $0.3827042-0.0908669\ii$ & $0.3827042-0.0908670\ii$ & $2.7\times10^{-6}\%$ \\
 & $100/8$  & $\mathrm{P}$ & $0.10572$ & $0.23815$ & $0.3799601-0.0676805\ii$ & $0.3799601-0.0676805\ii$ & $2.7\times10^{-8}\%$ \\
 & $100/8$  & $\mathrm{T}$ & $0.10981$ & $0.18069$ & $0.3437339-0.0609508\ii$ & $0.3437339-0.0609508\ii$ & $1.5\times10^{-7}\%$ \\
 & $1000/8$ & $\mathrm{L}$ & $0.05061$ & $0.07865$ & $0.3761147-0.0964706\ii$ & $0.3761147-0.0964706\ii$ & $3.9\times10^{-8}\%$ \\
 & $1000/8$ & $\mathrm{P}$ & $0.05123$ & $0.18265$ & $0.3808945-0.0851090\ii$ & $0.3808945-0.0851090\ii$ & $2.0\times10^{-8}\%$ \\
\hline
\end{tabular}
\end{table}

\FloatBarrier
Consequently, we find   from Figs. 11 and Table V that all three branches of L,P,T are stable against axial-quadruple perturbations because they all possess  damped QNM frequencies.

\subsubsection{Breaking on axial--polar isospectrality }
\label{sec:res_parity}

Finally, to quantify the breaking of Schwarzschild isospectrality, we compare the polar G-led  frequency $\omega_{2,{\rm g}}^+$ with  the axial frequency $\omega_2^-$ on the same scalarized black hole backgrounds via
\begin{equation}
\Delta\Omega=M\omega_{2,{\rm g}}^+-M\omega_2^-,\qquad
\Delta\gamma=-\mathrm{Im}(\Delta\Omega).\label{paritydifference}
\end{equation}
Considering  the $e^{-\ii\omega t}$ convention, $\mathrm{Re}(\Delta\Omega)>0$ indicates a faster polar oscillation, while  $\Delta\gamma>0$ shows a stronger polar damping.

\begin{figure}[!htbp]
\centering
\subfigure[\enspace Lower branch, $\mathrm{Re}(\Delta\Omega)$]{\label{fig:parity_a}\includegraphics[width=\spectrumpanelwidth]{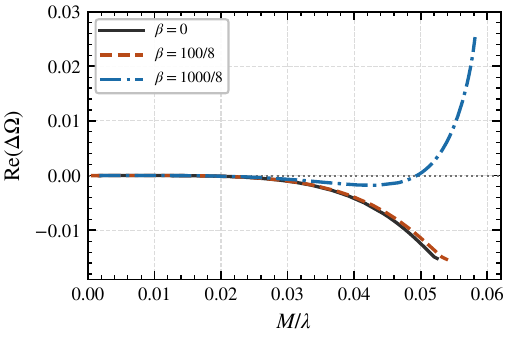}}
\hfill
\subfigure[\enspace Lower branch, $\Delta\gamma$]{\label{fig:parity_b}\includegraphics[width=\spectrumpanelwidth]{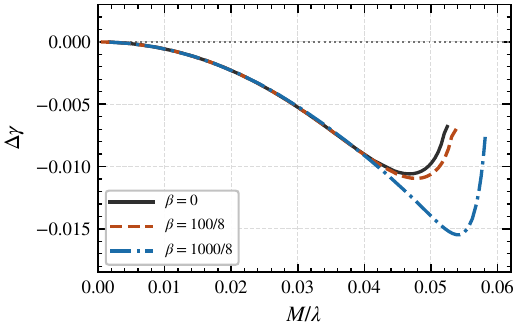}}
\par\smallskip
\subfigure[\enspace Primary and third branches, $\mathrm{Re}(\Delta\Omega)$]{\label{fig:parity_c}\includegraphics[width=\spectrumpanelwidth]{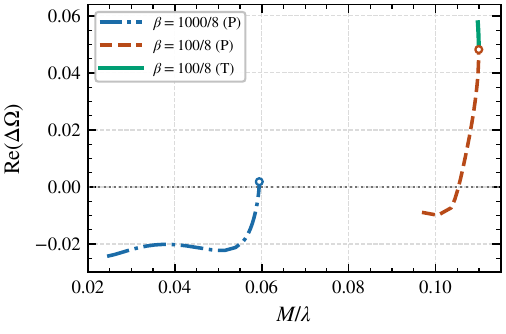}}
\hfill
\subfigure[\enspace Primary and third branches, $\Delta\gamma$]{\label{fig:parity_d}\includegraphics[width=\spectrumpanelwidth]{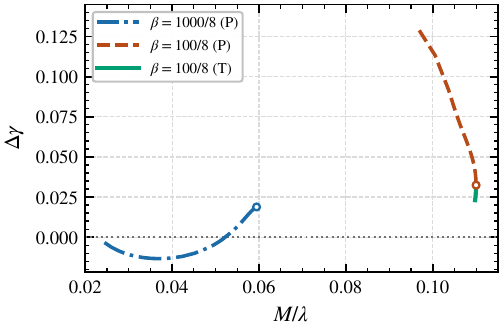}}
\caption{Polar minus axial-quadrupole frequency differences $\Delta\Omega=M\omega_{2,{\rm g}}^+-M\omega_2^-$ and $\Delta\gamma=-\mathrm{Im}(\Delta\Omega)$ versus $M/\lambda$ for $\beta=0,100/8,1000/8$: top row \protect\subref{fig:parity_a} and \protect\subref{fig:parity_b}, lower branch; bottom row \protect\subref{fig:parity_c} and \protect\subref{fig:parity_d}, primary and (angularly hyperbolic) third branches.  Dotted lines indicates the Schwarzschild isospectrality with $\Delta\Omega=0$ and $\Delta\gamma=0$.}\label{fig:parity}
\end{figure}

Figure~\ref{fig:parity} shows that $\Delta\Omega\to0$ as $M/\lambda\to0$ for the lower branch [see Figs.~\ref{fig:parity_a} and \ref{fig:parity_b}]. At finite mass, the polar mode decays more slowly than the axial mode  with a damping rate $14.8\%$ smaller on the lower branch with $\beta=1000/8$  at $M/\lambda=0.0506$, while $\mathrm{Re}(\Delta\Omega)$ becomes negative for $\beta=0$ and $100/8$ and positive near the fold for $\beta=1000/8$.
For the  primary branch with $\beta=1000/8$ [Figs.~\ref{fig:parity_c} and \ref{fig:parity_d}], $\mathrm{Re}(\Delta\Omega)$ is negative over most of the branch:  at $M/\lambda=0.0512$, the polar oscillation frequency is $5.84\%$ below the axial one.  As the mass decreases from the fold, $\Delta\gamma$ falls from $0.0188$ and changes sign near $M/\lambda\simeq0.051$.
In contrast, on the  primary branch with $\beta=100/8$, $\Delta\gamma$ increases from $0.0324$ at the fold to $0.1289$ at $M/\lambda=0.0969$. At $M/\lambda=0.1057$ ($q=0.238$), the polar oscillation frequency is $0.67\%$ higher than the axial frequency  and the polar damping rate is $110.0\%$ higher.
For  the third branch at $M/\lambda=0.1098$ ($q=0.181$), the polar oscillation frequency and damping rate exceed their axial counterparts by $16.4\%$ and $40.3\%$, respectively.

\begin{figure}[!htbp]
\centering
\subfigure[\enspace Axial]{\label{fig:complex_axial}\includegraphics[width=0.3\textwidth]{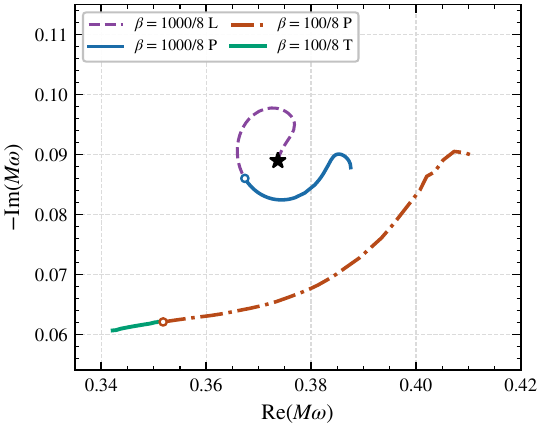}}
\subfigure[\enspace Polar G-led]{\label{fig:complex_grav}\includegraphics[width=0.3\textwidth]{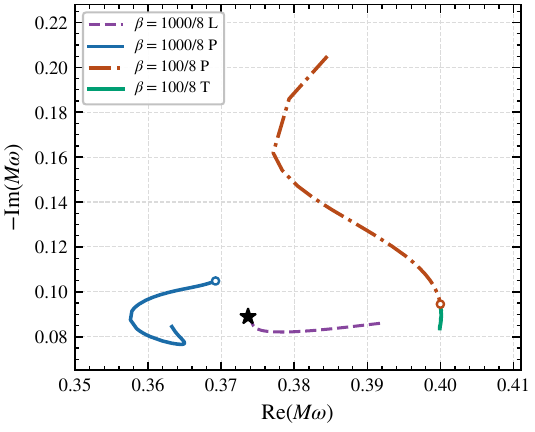}}
\subfigure[\enspace Polar scalar-led]{\label{fig:complex_scalar}\includegraphics[width=0.3\textwidth]{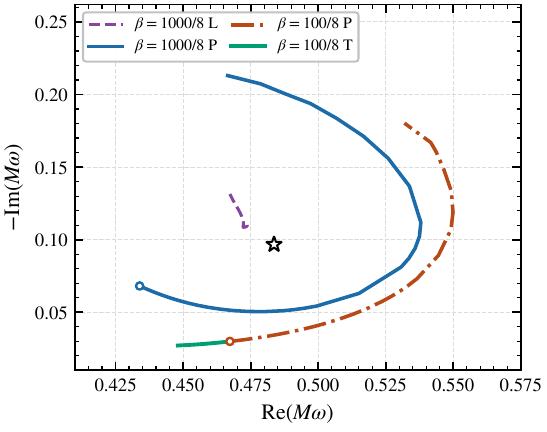}}
\caption{Quadrupole ($\ell=2$) spectral trajectories in the complex plane along the lower (L), primary (P), and third (T) branches: \protect\subref{fig:complex_axial}\hspace{0.35em}axial, \protect\subref{fig:complex_grav}\hspace{0.35em} polar G-led, and \protect\subref{fig:complex_scalar}\hspace{0.35em}polar scalar-led  modes. Open circles mark the folds, while the filled and open stars denote the Schwarzschild G-led and scalar-led modes, respectively.}
\label{fig:complex_plane}
\end{figure}

To illustrate the simultaneous evolution of the oscillation frequency and damping rate along each branch, we introduce Fig.~\ref{fig:complex_plane} which displays the quadrupole trajectories in the complex-frequency plane for the axial [\ref{fig:complex_axial}], polar G-led  [\ref{fig:complex_grav}], and polar  scalar-led [\ref{fig:complex_scalar}] sectors.
The axial and polar G-led  frequencies stay closer to the Schwarzschild value at $\beta=1000/8$ than at $\beta=100/8$, whereas for the  primary branch with$\beta=100/8$,  the polar G-led  frequency changes mainly through its damping rate [Fig.~\ref{fig:complex_grav}].  Meanwhile, the scalar-led mode in Fig.~\ref{fig:complex_scalar} arrives at $-\mathrm{Im}(M\omega)\simeq0.030$ and $0.051$ near the folds at $\beta=100/8$ and $1000/8$, respectively.
Moreover, watching for the representative solutions in Tables~\ref{tab:method_polar_quad} and \ref{tab:method_axial_quad}, the scalar-led frequency for the lower-branch with  $\beta=0$ and $1000/8$ at $M/\lambda\simeq0.0506$ nearly coincide, whereas the nearby primary branch with $\beta=1000/8$ at $M/\lambda\simeq0.0512$ differs from the lower branch in both its scalar-led frequency and its axial--polar splitting [see Fig.~\ref{fig:parity}].

\FloatBarrier

\section{Conclusions and discussion}
\label{sec:conclusion}
We have studied the linear perturbations of nonlinearly scalarized black holes in Einstein--scalar--Gauss--Bonnet gravity with a quartic--octic coupling, comparing with infinite branches of scalarized black holes found from spontaneous scalarization.
The allowed region for three branches included  small surviving  regions and folds between branches,  depending on the octic coupling $\beta$. 
For this purpose, we determined the hyperbolic regions from the squared radial and angular characteristic speeds. Then, we  obtained polar and axial QNM  spectra by  adopting direct integration (DI) and Chebyshev pseudospectral (PS). 

The lower branch has a growing polar monopole at $\beta=0,100/8,1000/8$. At $\beta=1000/8$, the growth rate vanishes where the lower and primary branches meet.  At $\beta=100/8$, by contrast, the primary and third branches meet at a separate fold and the third branch has a growing monopole in the hyperbolic region near this fold.  As the mass decreases along the primary and third branches, hyperbolicity is lost first in polar angular propagation and then in monopole radial propagation, while the primary branch also loses axial radial hyperbolicity at smaller masses.
The lower-branch monopole spectrum contains both growing and damped modes. The computed monopoles on the primary branch are damped.

With regard to the dipole and quadrupole cases, the axial and polar G-led quadrupoles approach the same Schwarzschild frequency as $M/\lambda\to0$ for  the lower branch, whereas at finite mass the scalarized black holes exhibit a spectral splitting. The polar G-led quadrupole decays more slowly than its axial counterpart on the lower branch and more rapidly on the  primary branch with $\beta=100/8$. At $\beta=1000/8$, the damping-rate difference changes sign along the primary branch, and the polar G-led mode on the lower branch connects to the polar scalar-led mode on the primary branch near the fold. Moreover, for the third branch with $\beta=100/8$, the decay times of the polar dipole and scalar-led quadrupole can both exceed the monopole growth time.
The computed polar dipole, polar quadrupole, and axial quadrupole modes are damped on all three branches.
Moreover, the primary branch could be a candidate for astrophysical applications.

In future work, we may construct scalarized black hole solutions for $\beta$ between $100/8$ and $1000/8$ and identify the coupling at which the lower and primary branches first join.  For each coupling, we will calculate the characteristic speeds and the monopole spectrum to find the mass range in which the solutions are both hyperbolic and radially stable.

\begin{acknowledgments}
This work is supported by the Natural Science Basic Research Program of Shaanxi Province (Program No.\ 2026JC-YBMS-0083), the National Natural Science Foundation of China (NSFC, Grant Nos.\ 12305064, 12365009, 12405064, 12565010, 12665010), and the Jiangxi Provincial Natural Science Foundation (Grant Nos.\ 20262BAC240347,20262BAC240348). Y.~S.~Myung was supported by the National Research Foundation of Korea (NRF) grant funded by the Korea government (MSIT) (Grant No.\ RS-2022-NR069013).
\end{acknowledgments}

\appendix

\section{Frequency-domain methods}
\label{sec:methods}

\subsection{Direct integration (DI)}
\label{sec:methods_di}

In the DI approach~\cite{Chandrasekhar:1975zza}, we construct local Frobenius and asymptotic series solutions obeying \eq{qboundary} at the horizon and at spatial infinity,
\begin{align}
\boldsymbol y_H&=\left(\frac{r-r_H}{r_H}\right)^{-\ii\omega/(2\kappa)}
\mathsf R_H(r)\sum_{j=0}^{p_H}\boldsymbol a_j
\left(\frac{r-r_H}{r_H}\right)^j,\nonumber\\
\boldsymbol y_\infty&=e^{\ii\omega r}\left(\frac{r}{M}\right)^{2\ii M\omega}
\mathsf R_\infty(r)\sum_{j=0}^{p_\infty}\boldsymbol b_j
\left(\frac{r_H}{r}\right)^j,\label{diseries}
\end{align}
where $\mathsf R_H$ and $\mathsf R_\infty$ collect the field-dependent algebraic powers. The linearized equations determine the series coefficients recursively~\cite{Leaver:1985ax,Nollert:1993zz}. Then, we integrate both bases to a matching radius $r_m$, using a four-dimensional first-order system for coupled polar modes and two-dimensional systems for the monopole, dipole, and axial modes. For damped modes, the outgoing phase decays along the complex exterior ray $r=r_m+L_\infty e^{\ii\theta}$, $L_\infty\ge0$, when $\mathrm{Im}(\omega e^{\ii\theta})>0$; for purely imaginary growing modes, integration proceeds along the real axis. At a QNM frequency the two subspaces share a solution, so the matching determinant vanishes,
\begin{equation}
\det\big[V_H(r_m,\omega),V_\infty(r_m,\omega)\big]=0,\label{dimatch}
\end{equation}
where the columns of $V_H$ and $V_\infty$ are the ingoing and outgoing basis solutions evaluated at $r_m$.

In the numerical implementation, we interpolate the background coefficients with Chebyshev polynomials of degree $N_{\rm bg}=96\text{--}128$ and set the horizon and infinity expansion orders to $p_H=10$ and $p_\infty=14$ (reduced to $4$--$5$ near $\Delta_H=0$). We choose the matching radius as $r_m=10r_H\text{--}12r_H$ for the coupled polar quadrupoles ($6r_H\text{--}10r_H$ in the strongly damped regime) and $r_m=3r_H$ for the two-dimensional systems. For damped modes, the complex exterior ray angle lies in $\theta\in[0.55,1.35]\,\mathrm{rad}$, with relative integration tolerances of order $10^{-10}\text{--}10^{-9}$.

\subsection{Chebyshev pseudospectral (PS) collocation}
\label{sec:methods_ps}

For the PS calculation~\cite{Jansen:2017oag,Lin:2016sch}, we compactify the exterior domain via $x=1-r_H/r\in[0,1)$ and factor out the boundary behavior of \eq{qboundary},
\begin{equation}
u_j=e^{\ii\omega r}(1-x)^{p_j-2\ii M\omega}
x^{h_j-\ii\omega/(2\kappa)}\widehat u_j(x),\label{spectralfactor}
\end{equation}
with $(p_j)=(-1,-1,-1,0,1)$ and $(h_j)=(-1,-1,-1,0,0)$ for $(H_0,H_1,H_2,K,\chi)$ in the coupled $\ell\ge 2$ polar system, $(p_j,h_j)=(-1,-1)$ for the constrained metric amplitudes and $(1,0)$ for the scalar perturbation in the reduced $\ell=0,1$ polar sectors, and corresponding horizon/infinity phase factorizations for the axial and monopole master variables.
Each regular amplitude $\widehat u_j(x)$ is expanded in a Chebyshev interpolant~\cite{Boyd2001,Trefethen2000,Canuto2006,Fornberg1996} at the open Gauss nodes
\begin{equation}
x_k=\frac{1}{2}\left[1-\cos\frac{(2k-1)\pi}{2N}\right],\qquad k=1,\ldots,N.\label{chebnodes}
\end{equation}
Subsequently, evaluating the phase-factored radial equations at the nodes and replacing radial derivatives by differentiation matrices produces the quadratic eigenvalue problem
\begin{equation}
[Q_0+\omega Q_1+\omega^2 Q_2]U=0,\label{spectralpencil}
\end{equation}
where $U$ stacks the values of the regular amplitudes $\widehat u_j$ at the collocation nodes and the square matrices $Q_0$, $Q_1$, and $Q_2$ collect the terms independent of $\omega$, linear in $\omega$, and quadratic in $\omega$, respectively.

Finally, introducing an auxiliary vector $W=\omega U$ converts \eq{spectralpencil} into the generalized eigenvalue problem
\begin{equation}
\begin{pmatrix}0&I\\-Q_0&-Q_1\end{pmatrix}\begin{pmatrix}U\\W\end{pmatrix}
=\omega\begin{pmatrix}I&0\\0&Q_2\end{pmatrix}\begin{pmatrix}U\\W\end{pmatrix},\label{spectralcompanion}
\end{equation}
where $I$ is the identity on the space of $U$. We solve \eq{spectralcompanion} with the QZ algorithm using $N\in\{52,64\}$ for polar $\ell=2$ branch scans (refined to $N=68\text{--}128$ for the DI comparisons), $N\in\{48,64,84,108\}$ for axial modes, and $N=40\text{--}80$ for $\ell=0,1$ modes, and compare the resulting frequencies against DI using \eq{eps2def}.

\begingroup
\linespread{1.35}\selectfont

\endgroup

\end{document}